\documentclass[a4paper,
               DIV=10,
               11pt,
               titlepage=off]{scrartcl}

\usepackage{amsthm,amsmath,amsfonts,amssymb}
\usepackage{braket,bbm,nicefrac}
\usepackage[utf8]{inputenc}
\usepackage[english]{babel}
\usepackage{fullpage}
\usepackage[normalem]{ulem} 
\usepackage{tcolorbox}
\usepackage{tikz}
\usetikzlibrary{positioning, arrows.meta, shapes, fit, calc}
\usetikzlibrary{matrix,arrows.meta}

\usepackage[dvipsnames]{xcolor}

\usepackage[colorlinks=true,linkcolor=blue,urlcolor=blue,citecolor=blue,anchorcolor=green,pdfusetitle]{hyperref}
\usepackage{dsfont,xspace,xparse}
\usepackage{newtxtt,microtype}
\usepackage{tabularx,xifthen,afterpage,booktabs}
\usepackage{qcircuit,algpseudocode,algorithm}
\usepackage{newunicodechar}
\newunicodechar{−}{-}
\usepackage{ytableau}
\usepackage{upgreek}
\usepackage{graphicx} 
\graphicspath{{./Figures/}}

\usepackage[capitalise,nameinlink,noabbrev]{cleveref}
\crefname{lemma}{lemma}{lemmas}
\crefname{proposition}{proposition}{propositions}
\crefname{definition}{definition}{definitions}
\crefname{theorem}{theorem}{theorems}
\crefname{conjecture}{conjecture}{conjectures}
\crefname{corollary}{corollary}{corollaries}
\crefname{example}{example}{examples}
\crefname{section}{section}{sections}
\crefname{appendix}{appendix}{appendices}
\crefname{figure}{figure}{figures}
\crefname{equation}{eq.}{eqs.}
\crefname{table}{table}{tables}
\crefname{algorithm}{protocol}{protocols}

\newtheorem{theorem}{Theorem}
\newtheorem{definition}[theorem]{Definition}
\newtheorem{corollary}[theorem]{Corollary}
\newtheorem{proposition}[theorem]{Proposition}
\newtheorem{lemma}[theorem]{Lemma}

\newtheorem*{remark*}{Remark}

\usepackage[backend=biber,
            style=trad-alpha,
            sorting=nty,
            doi=false,
            isbn=false,
            url=false,   
            backref,
            backrefstyle=three,
            maxbibnames=20,
            maxcitenames=2]{biblatex}
\usepackage{csquotes}
\bibliography{refs}
\newbibmacro{string+doi}[1]{\iffieldundef{doi}{#1}{\href{https://dx.doi.org/\thefield{doi}}{#1}}}
\DeclareFieldFormat{title}{\usebibmacro{string+doi}{\mkbibemph{#1}}}
\DeclareFieldFormat[article]{title}{\usebibmacro{string+doi}{\mkbibquote{#1}}}
\DeclareFieldFormat[incollection]{title}{\usebibmacro{string+doi}{\mkbibquote{#1}}}
\DeclareFieldFormat[inproceedings]{title}{\usebibmacro{string+doi}{\mkbibquote{#1}}}
\renewbibmacro{in:}{}
\DefineBibliographyStrings{english}{%
  backrefpage = {page},
  backrefpages = {pages},
}

\numberwithin{equation}{section}
\numberwithin{theorem}{section}

\DeclareMathOperator{\tr}{Tr}

\newcommand*{\NC}{\mathsf{NC}}

\newcommand*{\AC}{\mathsf{AC}}
\newcommand*{\ACC}{\mathsf{ACC}}
\newcommand*{\TC}{\mathsf{TC}}
\newcommand*{\QNC}{\mathsf{QNC}}

\newcommand{\AND}{\mathsf{AND}}
\newcommand{\OR}{\mathsf{OR}}
\newcommand{\NOT}{\mathsf{NOT}}

\definecolor{ClassInk}{HTML}{171717}
\definecolor{ClassLine}{HTML}{747474}
\definecolor{QuantumLine}{HTML}{62516F}
\definecolor{ThresholdFill}{HTML}{F6F6F6}
\definecolor{ModFill}{HTML}{ECECEC}
\definecolor{CountFill}{HTML}{E1E1E1}
\definecolor{QuantumFill}{HTML}{DFD5EA}
\definecolor{ClassFill}{HTML}{F2F2F2}
\definecolor{HlfDot}{HTML}{000000}
\definecolor{BoardDot}{HTML}{A44231}

\definecolor{OliveGreen}{RGB}{60,76,36}

\title{Shallow quantum circuits beat prime modular circuits}
\author{
\large{Michael de Oliveira} \thanks{Hon Hai (Foxconn) Quantum Computing Research Center. Email: \texttt{michael.de.oliveira@foxconn.com}.}
    \and
\large{Min-Hsiu Hsieh} \thanks{Hon Hai (Foxconn) Quantum Computing Research Center. Email: \texttt{min-hsiu.hsieh@foxconn.com}.}
}

\begin{document}

\maketitle

\begin{abstract}
Constant-depth quantum circuits can exhibit remarkable computational power on tasks with many output bits, despite using only a few layers of gates. This makes them both a natural model for near-term quantum hardware and a setting for studying what quantum computation can achieve with limited resources. Yet it remains open how far their advantage over classical circuits extends.

Here we give a stronger separation for search problems. For every fixed prime $p$, we introduce a family of two-dimensional board games in which the solver must find a valid walk. These games admit exact $\QNC^0$ solvers but are provably hard for $\AC^0[p]$, the class of shallow classical circuits with unbounded-fan-in modular gates. With parallel repetition, we obtain a subexponentially small upper bound on the average success of polynomial-size randomized $\AC^0[p]$ circuits under independent uniform turn symbols.

Our quantum solvers use a chain of gate-teleportation gadgets to produce a winning sequence of moves without playing the game one move at a time. On the classical side, we combine Razborov--Smolensky polynomial approximation with a character-based rank argument to bound the probability that a circuit returns a valid answer. Our approach gives a lower bound directly for the search problem, without reducing it to a decision problem, and may apply to other search problems with suitable algebraic validity conditions.
\end{abstract}
 
\clearpage
\tableofcontents
\clearpage

\section{Introduction}
A basic goal of quantum complexity theory is to understand the relative power of quantum and classical computation. One way to make this comparison concrete is to ask what classical resources are needed to match a quantum computation. Surprisingly, the challenge arises already at constant depth: under complexity-theoretic assumptions, some quantum circuits with only a bounded number of sequential gate layers produce distributions that are hard to sample from efficiently on a classical computer~\cite{aaronson2011computational,terhal2002adaptive}. The same depth restriction makes these circuits natural models of short-time quantum evolution and attractive candidates for demonstrations of quantum advantage~\cite{bouland2025exponential,kondo2022quantum,arute2019quantum}. It also provides a concrete constraint for analysis~\cite{landau2025learning} and compilation \cite{vasconcelos2026depth}.

Yet the power of shallow quantum circuits depends on the task. For Boolean decision problems whose answer is read directly from a single output qubit, bounded-fan-in constant-depth quantum circuits are no more expressive than classical $\NC^0$ circuits. In both models, a single output depends on only a constant number of input bits in its backward light cone. In a search problem, the solver may return any valid answer. Each output bit still obeys the same light-cone bound, but validity can depend on correlations among many output bits.  Bravyi, Gosset, and K\"onig exploited such correlations to obtain the first unconditional separation between shallow quantum and bounded-fan-in classical circuits for a search problem~\cite{bravyi2018quantum}. 

Subsequent work established average-case separations~\cite{LeGall21}, obtained noise-robust separations with geometrically local quantum gates~\cite{Bravyi2020}, and proved a depth hierarchy within $\QNC^0$ while retaining a separation from $\NC^0$~\cite{Hsieh26}. A key step toward answering how far the advantage extends was to strengthen the classical lower bound to cover unbounded-fan-in $\AC^0$ circuits~\cite{watts19}. This raises a natural question:

\begin{quote}
\emph{How powerful must classical circuits be to match constant-depth quantum circuits on search problems?}
\end{quote}

The next natural comparison is with $\AC^0[p]$, which extends $\AC^0$ by adding unbounded-fan-in gates that test a sum modulo a fixed prime $p$. These gates let shallow circuits evaluate fixed-degree polynomials over $\mathbb F_p$, making this a useful model for parallel finite-field arithmetic~\cite{kopparty2011complexity,lovett2011bounded}. 
Earlier separations from $\AC^0[p]$ relied on interaction or on resources beyond $\QNC^0$~\cite{grier2020interactive,watts19,Grilo26}. This left open whether a search problem could separate plain $\QNC^0$ circuits from $\AC^0[p]$.

\subsection{Main result}

Our main result shows that adding prime-modular gates does not close the gap. For every fixed prime $p$, we give a search problem that plain $\QNC^0$ circuits solve exactly, but that is hard on average for randomized $\AC^0[p]$ circuits. 

\begin{theorem}[Informal]
For every fixed prime $p$, the family of search problems $\mathfrak R_p:\{0,1\}^n \times \{0,1\}^{O(n)}$ can be solved with certainty on every input by polynomial-time uniform, constant-depth, linear-size quantum circuits. In contrast, for every fixed depth $d$, there is a $\gamma>0$ such that any randomized $\AC^0[p]$ circuit of depth at most $d$ and size at most $\exp(\gamma n^{1/(4d)})$ succeeds with probability at most $\exp(-\Omega(n^{1/(4d)}))$ on uniformly random instances.
\end{theorem}

\begin{figure}[H]
\centering
\begin{tikzpicture}[
  threshold box/.style={rounded corners=7pt,line width=.70pt},
  class box/.style={rounded corners=6pt,line width=.72pt},
  NC box/.style={rounded corners=8pt,line width=.70pt},
  quantum box/.style={rounded corners=6pt,line width=.93pt},
  class label/.style={text=ClassInk,font=\large,inner sep=0pt},
]
  \coordinate (threshold origin) at (.82,.31);
  \coordinate (threshold top) at (10.00,4.68);
  \coordinate (class origin) at (1.08,.61);
  \coordinate (mod top) at (7.75,3.64);
  \coordinate (ac origin) at (1.34,.91);
  \coordinate (ac top) at (5.60,2.84);
  \coordinate (nc origin) at (1.60,1.21);
  \coordinate (nc top) at (4.28,2.16);
  \coordinate (quantum origin) at (.23,1.33);
  \coordinate (quantum top) at (1.95,5.00);
  \coordinate (hlf) at (1.515,3.24);
  \coordinate (board) at (1.515,4.16);

  \path[threshold box,fill=ThresholdFill] (threshold origin) rectangle (threshold top);
  \path[class box,fill=ModFill] (class origin) rectangle (mod top);
  \path[class box,fill=ClassFill] (ac origin) rectangle (ac top);
  \path[NC box,fill=white] (nc origin) rectangle (nc top);
  \path[quantum box,fill=QuantumFill,fill opacity=.66] (quantum origin) rectangle (quantum top);

  \draw[threshold box,ClassLine]
    (quantum top |- threshold top) -- (threshold top) --
    (threshold top |- threshold origin) -- (threshold origin) --
    (threshold origin |- quantum origin);
  \draw[class box,ClassLine] (class origin) rectangle (mod top);
  \draw[class box,ClassLine] (ac origin) rectangle (ac top);
  \draw[NC box,ClassLine] (nc origin) rectangle (nc top);
  \draw[quantum box,QuantumLine] (quantum origin) rectangle (quantum top);

  \node[class label] at (3.12,1.685) {$\mathrm{NC}^{0}$};
  \node[class label,anchor=east] at (5.27,2.48) {$\mathrm{AC}^{0}$};
  \node[class label,anchor=east] at ([xshift=-9pt,yshift=-10pt]mod top) {$\mathrm{AC}^{0}[p]$};
  \node[class label] at (1.09,4.70) {$\mathrm{QNC}^{0}$};
  \node[class label,anchor=east] at ([xshift=-9pt,yshift=-11pt]threshold top) {$\mathrm{TC}^{0}$};

  \filldraw[fill=HlfDot,draw=white,line width=.9pt] (hlf) circle[radius=3.8pt];
  \filldraw[fill=BoardDot,draw=white,line width=.9pt] (board) circle[radius=3.8pt];

  \path[use as bounding box] (quantum top) -- ++(0,14pt);
\end{tikzpicture}
\caption{Strict containments among the classical constant-depth circuit classes are shown. The black dot marks the Relaxed Parity Halving problem, which has exact solvers in $\QNC^0$ and $\AC^0[2]$ but no bounded-error solver in $\AC^0$~\cite{watts19}. Its placement in the prime-modular region refers to $p=2$. This problem also yield separations from biased polynomial threshold circuits ~\cite{Grewal24,de2025unconditional}. We omit this class for visual clarity; see the containment diagram in~\cite{de2025unconditional}. 
The brown dot marks our repeated rotated-board search problem, which, for every fixed prime $p$, has exact solvers in $\QNC^0$ and $\TC^0$ but no bounded-error solver in $\AC^0[p]$.}
\label{fig:contaiments}
\end{figure}
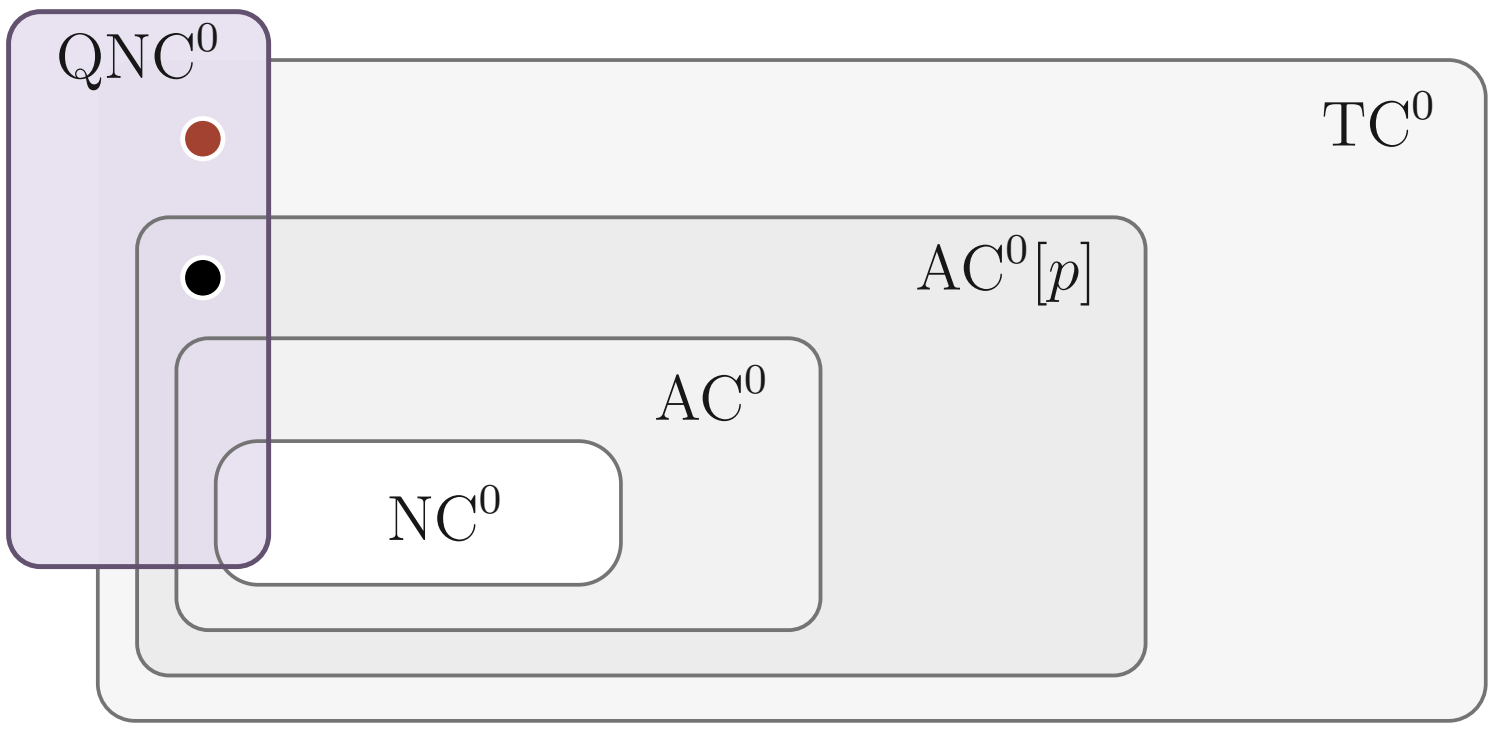

To our knowledge, this is the first unconditional separation from $\AC^0[p]$ for search problems in the plain $\QNC^0$ model. Earlier separations used quantum advice~\cite{watts19,Grewal24}, unbounded-fan-in quantum gates~\cite{grier2026}, interleaved quantum and $\AC^0$ classical computation~\cite{Grilo26}, or interaction~\cite{grier2020interactive}.\footnote{These models remain of independent interest because they go beyond plain $\QNC^0$: with polynomially many classical input copies, $\mathsf{QAC}^0$ computes every $\TC^0$ function with bounded error~\cite{grier2026}; interleaving $\QNC^0$ with $\AC^0$ processing of measurement outcomes enables GHZ-state preparation on arbitrarily many qubits~\cite{Grilo26}.} Our construction uses none of these resources. \Cref{fig:contaiments} shows how our separation fits into the known relationships among shallow circuit classes.

The circuits use qubit Clifford+$T$ for $p=2$ and native $p$-dimensional Clifford+$T_p$ supplemented by a two-level Hadamard $H_{\pm}$ for odd $p$.\footnote{For odd $p$, $H_{\pm}$ has no exact Clifford+$T_p$ implementation: its transition probability $1/2$ lies outside $\mathbb Z[1/p]$ (see~\cite{glaudell2024exact} for $p=3$).} The gate $H_{\pm}$ acts as the ordinary Hadamard on the ordered levels $\ket{1},\ket{-1}$ and leaves all other levels unchanged. Two-level operations are standard in qudit compilation~\cite{o2006parallelism}, and the level-selective control needed to implement them has been demonstrated in trapped-ion qudits~\cite{ringbauer2022universal}. Thus, for each fixed $p$, our circuits use the same finite gate set at every input length, in contrast to other shallow-circuit constructions that use single-qubit rotations whose angles vary with the input length~\cite{briet24,BeneWatts2026unconditional,takahashi2016collapse}. This distinction matters for circuit depth: over a fixed finite gate set of bounded arity, the depth needed to approximate arbitrary single-qubit rotations grows with the required precision in the worst case~\cite{vasconcelos2026depth}.\footnote{Even for $\QNC^0$ with quantum fan-out, it remains open whether arbitrary single-qubit rotations can be synthesized to arbitrary precision in constant depth over a fixed finite gate set without a supplied catalyst~\cite{Kim2026catalyticzrotations}.} 
The circuit family is also polynomial-time uniform: a deterministic classical algorithm outputs the description of the circuit for input length $n$ in time polynomial in $n$.

We prove the classical lower bound directly for the search problem. Earlier proofs turned a classical search solver into a circuit for a hard decision problem \cite{watts19,Grilo26}. However, requiring such a reduction limits the range of search problems to which the approach applies and may miss problems that exhibit an even larger quantum advantage \cite{slote24,blanc2026proof}. Our proof instead analyzes whether the circuit's full output is valid. We use the Razborov--Smolensky method to approximate all output bits simultaneously \cite{smolensky1987algebraic}, then use a multiplicative rank bound to turn the degree bounds on these approximations into an upper bound on joint success. This suggests a way to prove lower bounds for other search problems whose validity predicates have suitable algebraic structure, without first finding a reduction to a decision problem.

\subsection{Technical Overview}\label{sec:clb-roadmap}

Separating $\QNC^0$ from $\AC^0[p]$ for search problems requires meeting two constraints at once: the relation must admit a bounded-fan-in quantum solver of constant depth, and it must remain hard for shallow classical circuits with modular gates.

One way to establish classical hardness is to draw on the Razborov--Smolensky lower bounds, which primarily concern decision problems. Parity Bending illustrates this strategy: taking the parity of the solver's output would turn an $\AC^0[2]$ solver for the search problem into an $\AC^0[2]$ circuit for a hard decision problem~\cite{watts19}. In its simplest form, this strategy builds the reduction into the validity predicate by requiring that $R(x,y)=1$ imply $f(y)=\mathrm{Mod}(x)$, where $f$ is computable in the classical circuit class under consideration. Every valid answer thus determines the hard modular value.

The difficulty is meeting the quantum constraint at the same time. The quantum solver for Parity Bending uses quantum advice. Without such resources, it is unclear whether simple classical postprocessing of a $\QNC^0$ solver's output can recover a decision function that is hard for the corresponding classical circuit class. Known limitations on restricted postprocessing and in related models illustrate this difficulty~\cite{slote24,Hoban_2011,Oliveira2024quantumadvantagein}. They do not rule out decision reductions in general, but motivate seeking a lower bound directly for the search problem.

\subsubsection*{Designing the search problem} 
We design a search problem that keeps the modular computation in the validity test, but a valid answer alone leaves more than one possible value for the modular sum. The quantum solver must therefore satisfy a condition that depends on the sum without having to compute it directly.

\paragraph{Our board games.} To see how this works, consider our board search problem for $p=3$, played on a $3\times3$ board. The piece starts at $(0,0)$. Given an input $x=(x_1,\ldots,x_n)$ and a proposed answer $y=(y_1,\ldots,y_n)\in(\mathbb F_3^2)^n$, we first take $x_1$ turns and then apply the push $y_1$. Each turn follows one of the arrows in Figure~\ref{fig:board}. For example, a turn leaves the piece at $(0,0)$ if it is already there, while two turns take it from $(0,2)$ to $(0,1)$. A push $(a,b)$ moves the piece $a$ rows down and $b$ columns to the right, with wraparound at the edges of the board. The turns and pushes alternate:
\[
x_1\longrightarrow y_1\longrightarrow x_2\longrightarrow y_2 \longrightarrow\cdots\longrightarrow x_n\longrightarrow y_n.
\]
The walk is valid if the piece ends at an allowed position after the last push $y_n$. The sum $\sum_{i=1}^n x_i$ modulo $4$ selects one of the four patterns of allowed positions shown in Figure~\ref{fig:board-allowed}. We define the rotating-board games for all primes in \Cref{sec:boards}.

\begingroup
\definecolor{pThreeBlue}{HTML}{214E78}
\definecolor{pThreeRust}{HTML}{924520}

\tikzset{
  pThreeGrid/.style={draw=black!45,line width=.35pt},
  pThreeArrow/.style={
    ->,>=stealth,line width=1pt,
    shorten <=2.5pt,shorten >=2.8pt
  }
}

\newcommand{\pThreeGrid}{%
  \foreach \g in {-.5,.5,1.5,2.5}{%
    \draw[pThreeGrid] (\g,-.5)--(\g,2.5);
    \draw[pThreeGrid] (-.5,\g)--(2.5,\g);
  }%
}

\newcommand{\pThreeAxes}{%
  \foreach \g in {0,1,2}{%
    \node[font=\scriptsize] at (\g,-.82) {\g};
    \node[font=\scriptsize] at (-.84,\g) {\g};
  }%
  \node[font=\scriptsize,anchor=east,inner sep=0pt]
    at (-.60,-.83) {\(a\downarrow\)};
  \node[font=\scriptsize,anchor=west,inner sep=0pt]
    at (2.47,-.83) {\(b\rightarrow\)};
}

\newcommand{\pThreeCaption}[1]{%
  \refstepcounter{figure}%
  \textnormal{Figure~\thefigure: #1}%
}

\newcommand{\pThreeAllowed}[2]{%
  \begin{tikzpicture}[x=.48cm,y=-.48cm,baseline=(current bounding box.north)]
    \node[font=\small] at (.88,-1.95) {\(\sum_{i} x_i\equiv #1\pmod 4\)};
    \pThreeGrid\pThreeAxes
    \foreach \ay in {0,1,2}{%
      \foreach \bx in {0,1,2}{%
        \pgfmathtruncatemacro{\forbidden}{%
          ifthenelse(#1==0,\bx==0,
          ifthenelse(#1==1,mod(\ay+\bx,3)==0,
          ifthenelse(#1==2,\ay==0,\ay==\bx)))}%
        \ifnum\forbidden=1
          \node at (\bx,\ay) {\(\times\)};
        \else
          \node at (\bx,\ay) {\(\checkmark\)};
        \fi
      }%
    }%
    \node[font=\scriptsize] at (.9,3.12) {#2};
    \ifnum#1=3
      \node[font=\scriptsize\bfseries] at (.9,3.96) {Used below};
    \fi
  \end{tikzpicture}%
}

\par\medskip\noindent
\begin{minipage}[c]{.44\linewidth}
  \centering
  \begin{tikzpicture}[x=1.55cm,y=-1.55cm]
    \pThreeGrid\pThreeAxes
    \draw[pThreeArrow,pThreeBlue] (1,0)--(0,1);
    \draw[pThreeArrow,pThreeBlue] (0,1)
      ..controls (.68,.83) and (1.45,.26)..(2,0);
    \draw[pThreeArrow,pThreeBlue] (2,0)
      ..controls (2.26,0) and (2.38,.06)..(2.38,.32)
      --(2.38,2.12)
      ..controls (2.38,2.33) and (2.33,2.38)..(2.10,2.38)
      --(.30,2.38)
      ..controls (.10,2.38) and (.04,2.15)..(0,2);
    \draw[pThreeArrow,pThreeBlue] (0,2)
      ..controls (-.64,.98) and (-.04,.27)..(1,0);
    \foreach \bx/\ay/\nx/\ny in {1/1/2/1,2/1/2/2,2/2/1/2,1/2/1/1}
      \draw[pThreeArrow,pThreeRust] (\bx,\ay)--(\nx,\ny);
    \draw[pThreeArrow,black] (0,0)
      ..controls (-.46,-.40) and (.46,-.40)..(0,0);
    \foreach \bx in {0,1,2}{%
      \foreach \ay in {0,1,2}{%
        \fill (\bx,\ay) circle (1.5pt);
      }%
    }%
  \end{tikzpicture}
\end{minipage}\hfill
\begin{minipage}[c]{.54\linewidth}
  \centering
  \begin{tabular}{@{}c@{\hspace{.45cm}}c@{}}
    \pThreeAllowed{0}{\(b=0\) forbidden}&
    \pThreeAllowed{1}{\(a+b\equiv0\pmod3\) forbidden}\\[4pt]
    \pThreeAllowed{2}{\(a=0\) forbidden}&
    \pThreeAllowed{3}{\(a=b\) forbidden}
  \end{tabular}
  \par\smallskip
  {\small \(\checkmark\) valid \(\cdot\) \(\times\) forbidden}
\end{minipage}

\par\nobreak\smallskip\noindent
\begin{minipage}[t]{.44\linewidth}
  \centering
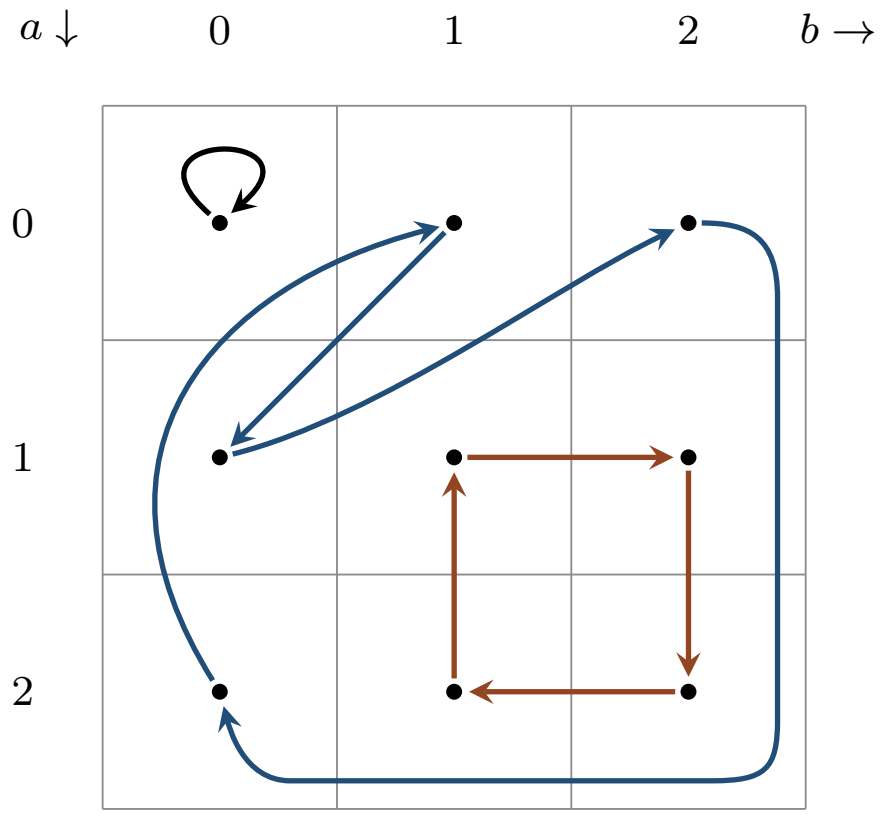
  \pThreeCaption{Turns on the board}\label{fig:board}
\end{minipage}\hfill
\begin{minipage}[t]{.54\linewidth}
  \centering
  \pThreeCaption{Allowed final cells}\label{fig:board-allowed}
\end{minipage}
\par

\vspace{0.5cm}

\noindent\textit{Example.} The input \(x=(1,1,1)\) asks for one turn at each step. Its sum is \(1+1+1\equiv3\pmod4\), so use the bottom-right board in Figure~\ref{fig:board-allowed}: only cells with \(a=b\) are forbidden. The solver chooses the same push \((1,0)\) after each turn. It moves the piece down one row, wrapping from row \(2\) to row \(0\).

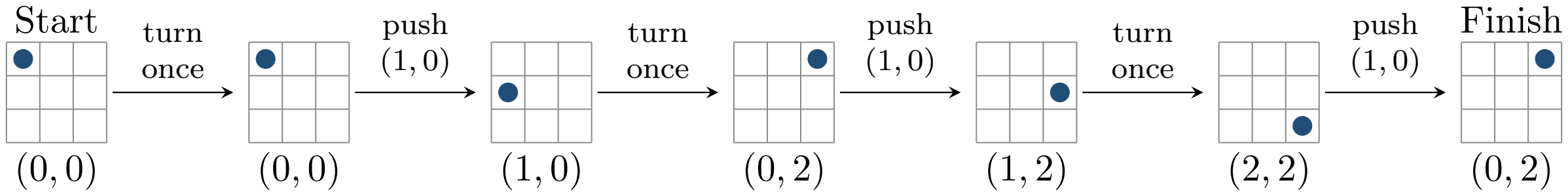
\newcommand{\pThreeState}[4]{%
  \begin{scope}[shift={(#1,0)},x=.31cm,y=-.31cm]
    \pThreeGrid
    \fill[pThreeBlue] (#3,#2) circle (2.6pt);
    \node[font=\small] at (1,3.35) {\((#2,#3)\)};
    \ifnum#4=1 \node[font=\small] at (1,-1.18) {Start};\fi
    \ifnum#4=2 \node[font=\small] at (1,-1.18) {Finish};\fi
  \end{scope}}
\newcommand{\pThreeMove}[3]{%
  \draw[->,>=stealth] (#1+.83,-.31)--(#1+1.95,-.31)
    node[midway,above,align=center,font=\scriptsize] {#2\\#3};}
\par\medskip\noindent
\resizebox{\linewidth}{!}{%
\begin{tikzpicture}[x=1cm,y=1cm]
  \pThreeState{0}{0}{0}{1}      \pThreeMove{0}{turn}{once}
  \pThreeState{2.25}{0}{0}{0}   \pThreeMove{2.25}{push}{\((1,0)\)}
  \pThreeState{4.5}{1}{0}{0}    \pThreeMove{4.5}{turn}{once}
  \pThreeState{6.75}{0}{2}{0}   \pThreeMove{6.75}{push}{\((1,0)\)}
  \pThreeState{9}{1}{2}{0}      \pThreeMove{9}{turn}{once}
  \pThreeState{11.25}{2}{2}{0}  \pThreeMove{11.25}{push}{\((1,0)\)}
  \pThreeState{13.5}{0}{2}{2}
\end{tikzpicture}}

\par\smallskip\noindent
The final cell is \((0,2)\), numbered \(2\). It is valid because \(0\ne2\).
\par\endgroup

\smallskip
\paragraph{The winning predicate.}
The $3\times3$ example shows how turns and pushes determine the final position and how the modular sum of the input selects the forbidden line. We now switch to the binary board ($p=2$), where a simpler algebraic expression makes it easier to see why a valid answer alone does not determine the sum. Let $\omega\in\mathbb F_4$ have order $3$, and write $y=(y_0,\ldots,y_n)$ for the pushes, with $y_0$ the initial push. The validity test is
\[
R(x,y)=1
\quad\Longleftrightarrow\quad
\omega^{(\sum_{j=1}^n x_j)\bmod 3}
\left(y_0^2+\sum_{i=1}^n\omega^{\sum_{j>i}x_j}y_i\right)
\in \{\omega,\omega^2\}.
\]
The expression in parentheses depends on both $x$ and $y$, but not on $x_1$. Starting from any valid pair $(x,y)$, vary only $x_1$ over the three residues. The product then takes each of the three nonzero values in $\mathbb F_4$, exactly two of which are accepted. Thus every valid answer is compatible with at least two distinct input sums modulo $3$. 

This property holds for every prime $p$: the validity test depends on the modular sum, yet every valid answer is compatible with at least two distinct values of that sum. We derive the predicates for odd primes in  \Cref{sec:predicate}.

On the classical side, checking whether a proposed answer is valid is hard for $\AC^0[p]$, but this does not establish that finding a valid answer is hard. We prove the search lower bound directly by bounding how often a classical circuit's output satisfies the validity predicate.

\subsubsection*{Constructing the quantum solvers}

Our quantum solvers use a chain of gate-teleportation gadgets to reproduce the algebra of the board walk without carrying out its moves sequentially. \Cref{fig:quantum-board-chain} shows the circuit architecture for odd primes. We identify board positions and pushes with Pauli displacement labels and choose a Clifford $U$ whose conjugation action on these labels implements one turn of the board. This action has order $p+1$, so an input symbol $x_i$ prescribing $x_i$ turns is represented by $U^{x_i}$.

The circuit prepares a separate entangled pair for each instruction and applies $U^{x_i}$ to one half. Bell measurements join neighboring pairs, composing the turn gates by gate teleportation and introducing a Pauli correction at each join. With the rightmost operator acting first, the product has the form
\[
U^{x_n}P_{n-1}U^{x_{n-1}}\cdots U^{x_2}P_1U^{x_1}.
\]
The key is to report the label of each $P_i$ as a push rather than undo the correction. The product then describes the alternating turns and pushes up to the point where only the final push remains. We give the teleportation composition rules in \Cref{sec:joining}.

To see what the final measurement must accomplish, collect the Pauli corrections on the left. Because $U$ is Clifford, moving a correction past a turn transforms its label just as that turn transforms a push on the board. Conditioned on the Bell outcomes, the endpoint registers in the odd-prime circuit therefore carry the gate state of
\[
P_{\mathrm{net}}U^t,\qquad t=\Bigl(\sum_i x_i\Bigr)\bmod(p+1),
\]
up to a global phase. This form separates the two ingredients of the final move: the label of $P_{\mathrm{net}}$ gives the piece's position before the last push, while the residue $t$ in $U^t$ determines which final positions are allowed.

The endpoint measurement does not need to recover either quantity. Indeed, without conditioning on the intervening Bell outcomes, the endpoints are maximally mixed whenever they come from distinct pairs. What matters is how the final outcome is correlated with the earlier ones. We construct a fixed endpoint measurement that gives zero probability to any final push that would complete a losing walk.

For odd primes, we specify the circuit in \Cref{sec:odd} and show that the endpoint measurement rules out losing outcomes by destructive interference. For $p=2$, we prepend the gate state of a fixed unitary to the chain of turn gates and close the chain with a Bell measurement. We describe this construction in \Cref{sec:binary} and show that it likewise rules out all losing outcomes.

Finally, conditioning on the Bell outcomes is only a step in the analysis: the endpoint measurement does not depend on those outcomes. All pairs are prepared in parallel, and the Bell and endpoint measurements act on disjoint registers and can be performed simultaneously. For each fixed prime $p$, this gives an exact, constant-depth, linear-size solver over a fixed finite gate set.

\subsubsection*{Proving classical hardness}
In \Cref{sec:classical-detailed}, we prove a direct algebraic lower bound for $\AC^0[p]$ circuits on these search problems. The proof proceeds in two steps.

First, recall that in the binary winning predicate, the term $\omega^{\sum_{j>i}x_j}$ records the turns after the $i$th push. For general $p$, we represent the corresponding terms exactly by characters over $\mathbb F_{p^2}$ and approximate the circuit's output bits by low-degree polynomials over $\mathbb F_p$ in the encoded input bits. Substituting these approximations into the algebraic validity predicates gives one loss polynomial per board (\Cref{sec:clb-approximation}). It takes value $0$ when the approximate output wins on that board and $1$ otherwise. Thus, testing validity of the full approximate output amounts to checking whether all these $0$--$1$ polynomials vanish.

Second, we bound the size of the common zero set by a rank argument (\Cref{sec:clb-rank}). Fix the approximating polynomials and write each board's loss polynomial as a vector of its values, with one entry per input. All these vectors are zero at every input on which the approximate output wins on all boards. Multiplying a loss polynomial by another polynomial preserves these zero entries. The resulting vectors can therefore vary only in the entries corresponding to losing inputs. This means that the number of linearly independent vectors we can construct is a lower bound on the number of losing inputs.

We use characters as multipliers because multiplying by a character shifts the frequencies of a loss polynomial. The turn terms have a regular frequency pattern, and the low degree of the push polynomials limits how much they can change it (\Cref{subsec:polyApprox,sec:clb-approximation}). This lets us choose shifts so that the products have distinct leading frequencies under a common ordering. Their value vectors are therefore linearly independent.

With several boards, a frequency label only needs the required pattern in one row: we use its character to multiply the loss polynomial for that board. The count factors across rows because the rows of a uniformly chosen frequency label are independent, even though the circuit can choose its pushes jointly across all boards (\Cref{subsubsec:counting,app:clb-count}). Finally, we account for the approximation error to obtain the bound for the original circuit.

\medskip

Finally, in \Cref{sec:theorem}, we choose the board parameters and combine the quantum upper bound with the classical lower bound to obtain the main separation.

\subsection{Related work}\label{sec:related-work}

We place our results in two contexts. First, we situate our main separation within the literature on quantum–classical circuit separations and then compare our classical lower-bound argument with existing techniques for search problems

\paragraph{Shallow quantum versus modular classical circuits.}
In a direction complementary to ours, earlier work separated $\QNC^0$ from the extension of $\AC^0$ obtained by adding biased polynomial threshold gates~\cite{de2025unconditional,Grewal24}. Our work continues this line with the rotated-board game, which separates $\QNC^0$ from a different extension of $\AC^0$: the class $\AC^0[p]$, obtained by adding unbounded-fan-in $\mathrm{MOD}_p$ gates.\footnote{For fixed depth $d$ and bias $k=\lfloor n^{1/(4d)}\rfloor$, a single biased threshold gate can compute majority on $k$ of the $n$ inputs, whereas polynomial-size $\AC^0[p]$ circuits cannot compute this padded majority. Conversely, $\AC^0[p]$ computes $\mathrm{MOD}_p$ with one gate, whereas polynomial-size depth-$d$ $\mathsf{GC}^0(k)$ circuits cannot~\cite{Kumar23}.}

Our rotated-board games and their quantum solvers are closely related to the constructions in~\cite{Caha2024singlequbitgate,Caha2026}, which also join a chain of gate-teleportation gadgets in parallel. We extend this approach by broadening the range of gates teleported and using measurements beyond the Bell basis, while retaining the local structure of the chain. Parallel Bell measurements were also used in earlier work to obtain further shallow quantum separations from $\NC^0$~\cite{coudron2021trading}.

\paragraph{Algebraic techniques for search lower bounds.}
Razborov--Smolensky approximation is the starting point for our classical lower bound~\cite{smolensky1987algebraic}, and dimension arguments using polynomial degree bounds have already been used to prove lower bounds for decision problems such as Majority~\cite{smolensky1987algebraic}. A related use of low-degree constraints and shifts of exponent supports appears in Kopparty's lower bounds for powering in finite fields~\cite{kopparty2011complexity}. Moreover, for a single board, the passage from independent character shifts to a bound on the number of losing inputs is an instance of the shift bound for abelian codes~\cite{feng2019shift}. Our argument uses the whole-block structure of the turn frequencies to find the required shifts: a plurality margin makes the ordering robust to the sparse changes introduced by the push polynomials. In this way, it combines established polynomial-approximation and shifting techniques to obtain a direct lower bound for search problems against $\AC^0[p]$ circuits. Direct lower bounds for shallow search problems also appear in Strong Range Avoidance, where Korten and Pitassi use a switching argument against depth-three $\AC^0$, introducing a Pigeonhole Switching Lemma tailored to that combinatorial setting~\cite{korten2024strong}, which differs substantially from ours.

For repeated boards, a common ordering makes character multiples of different loss functions linearly independent, even when the pushes on each board depend on all input rows. We thereby prove the modular-circuit lower bound directly for joint validity. This distinguishes our repetition argument from polynomial XOR and direct-product lemmas for predicting prescribed values of a fixed Boolean function~\cite{viola2007norms}.

\subsection{Outlook}

Our results introduce a new family of search problems on which constant-depth quantum circuits outperform prime-modular classical circuits. Building on a long line of work on parallel quantum computation~\cite{moore1999quantum,takahashi2016collapse,watts19,grier2020interactive,Grilo26,grier2026}, we obtain this separation without the additional resources used in earlier separations. This broadens the range of provable quantum advantages for theoretical study and potential experimental demonstration~\cite{google2026quantum}.

How far can this separation be pushed? Can $\QNC^0$ outperform $\ACC^0$, $\TC^0$, or stronger classical circuit classes on a search problem? Known lower bounds against $\ACC^0$, such as those of~\cite{williams14}, do not directly yield a search problem that is hard for $\ACC^0$ yet solvable in $\QNC^0$. For threshold circuits, proving a superpolynomial size lower bound for an explicit function remains open even at depth two when both layers allow arbitrary linear threshold gates~\cite{tal26}. Nevertheless, recent AI-assisted progress on circuit lower bounds~\cite{openai2026qacparity} gives us reason to hope that these tools can help uncover new techniques and lead to breakthroughs on these questions.

\bigskip
\subsubsection*{AI statement.}
The authors developed the overall approach: applying the polynomial method directly to search relations whose valid outputs need not reveal the answer to a hard decision problem, and repurposing gate-teleportation gadgets from earlier attempts to dequantize circuits related to those in~\cite{grier2020interactive}. GPT-6.1 Sol identified the specific unitaries used in the teleportation construction and assisted with parts of the proofs, further mathematical exploration, technical checks, literature searches, and exposition. The authors verified all mathematical results and proofs to which the model contributed, substantially revised the generated text, and take full responsibility for the manuscript.

\section{Preliminaries}

We first define search problems and specify the circuit models we compare. We then introduce the character basis used in the classical lower bound.

\paragraph{Search problems and success.}
A search problem is specified by a relation \(\mathcal R\subseteq\mathcal X\times\mathcal Y\). On input \(x\in\mathcal X\), the solver must return any \(y\in\mathcal Y\) such that \((x,y)\in\mathcal R\). The relation is total if every input has at least one valid output.

The success probability of a circuit \(C\) on input \(x\) is \(\Pr[(x,C(x))\in\mathcal R]\), where the probability is over the circuit's randomness or measurement outcomes. Its average success under an input distribution \(\mu\) is the expectation of this probability over \(x\sim\mu\). An exact solver succeeds with probability one on every input; a bounded-error solver succeeds with probability at least \(2/3\) on every input. Neither is required to sample from a particular distribution over valid outputs.

\paragraph{Constant-depth circuit classes.}
We use \(\mathrm{AC}^0[p]\) to refer to constant-depth Boolean circuits with unbounded fan-in AND, OR, and \(\mathrm{MOD}_p\) gates, and unary NOT gates. A \(\mathrm{MOD}_p\) gate outputs \(1\) if the sum of its inputs is zero modulo \(p\). Size is the number of gates, and we state the size bound separately. Our lower bounds allow nonuniform circuits and random input bits independent of the problem input, denoted \(\mathrm{AC}^0[p]/\mathsf{rpoly})\).

We write $\QNC^0$ for families of polynomial-size, constant-depth quantum circuits over a fixed finite gate set of bounded fan-in. Each gate acts on at most $K=O(1)$ registers, and circuit depth is the minimum number of sequential layers needed to implement the circuit, with gates on disjoint registers applied in parallel within each layer. Inputs are supplied in the computational basis, ancillas are initialized to $\lvert 0\rangle$. We use qubits for $p=2$ and native $p$-dimensional qudits for odd $p$; the gate set may depend on the fixed prime $p$, but not on the input length. Unless stated otherwise, $K=2$.

\paragraph{Characters of the turn-symbol space.}
Fix a prime \(p\) and set \(q=p+1\). For a positive integer \(m\), let \(G=(\mathbb Z/q\mathbb Z)^m\). Since \(\mathbb F_{p^2}^{\times}\) is cyclic and \(q\) divides \(p^2-1\), fix an element \(\zeta\in\mathbb F_{p^2}^{\times}\) of order \(q\).

For \(x,\alpha\in G\), define
\[
  \chi_\alpha(x)=\zeta^{\sum_{i=0}^{m-1}\alpha_i x_i}.
\]
The exponent is computed modulo \(q\), while the character takes values in \(\mathbb F_{p^2}\). We call \(\alpha\) the frequency label and write \(\operatorname{wt}(\alpha)\) for its number of nonzero
coordinates. For example, when \(m=4\), \(\chi_{(0,0,1,1)}(x)=\zeta^{x_2+x_3}\). Pointwise multiplication adds the labels: \(\chi_\alpha\chi_\beta=\chi_{\alpha+\beta}\).

The characters satisfy
\begin{equation}\label{eq:clb-orthogonality}
  \sum_{x\in G}\chi_\alpha(x)\chi_{-\beta}(x) =|G|\,\mathbf 1_{\{\alpha=\beta\}}.
\end{equation}
Indeed, the sum factors coordinate by coordinate. For each \(a=\alpha_i-\beta_i\), the corresponding factor \(\sum_{u=0}^{q-1}\zeta^{au}\) equals \(q\) if \(a=0\) modulo \(q\) and vanishes otherwise by the geometric-sum formula. Since \(p\nmid q\), the integer \(|G|=q^m\) is nonzero in \(\mathbb F_{p^2}\). Multiplying a linear relation among the characters by \(\chi_{-\beta}\) and summing over \(G\) therefore shows that the coefficient of \(\chi_\beta\) is zero. The \(|G|\) characters are thus linearly independent and form a basis for the space of \(\mathbb F_{p^2}\)-valued functions on \(G\), which has dimension \(|G|\). Every such function \(f\) has the unique expansion
\[
  f(x)=\sum_{\alpha\in G}\widehat f(\alpha)\chi_\alpha(x), \qquad \widehat f(\alpha) =\frac{1}{|G|}\sum_{x\in G}f(x)\chi_{-\alpha}(x).
\]

\section{Board games}\label{sec:boards}

In this section, we define the rotating-board game for a single board and extend it to the task of winning on $k$ boards at once. We then express the winning condition algebraically. 

\paragraph{Rules of play.} A piece starts at $(0,0)$ on a board with $p^2$ positions. Its walk consists of \textbf{turns} and \textbf{pushes}. A turn follows the arrow drawn at the piece’s current position leading to another position. The input tells us how many turns to take at each step. A push shifts the piece from its current position by an amount the solver chooses in each direction: how far to move along the rows and how far along the columns. The input also determines which positions are allowed at the end of the walk. To win, the solver must fill in the missing pushes so that the piece finishes at any one of those positions.

\begin{definition}[The rotating-board search \(\mathcal R_{p}\)]\label{def:search} 
For a prime \(p\), the board is defined by a plane \(V=\mathbb{F}_p^2\) with each position thus defined as \((a,b)\), with \(a,b\in\mathbb{F}_p\).The piece starts at \((0,0)\).

\medskip 
\textbf{Input.}
The input is a string \(x=(x_0,\ldots,x_{n-1})\in\{0,\ldots,p\}^n\). Each \(x_i\) specifies how many turns to take: \(0\) means stay put,\(1\) means follow one arrow, and so on up to \(p\).

\medskip 
\textbf{Output.}
The solver chooses one push per input symbol, encoded by \(y_0,\ldots,y_{2n-1}\in\mathbb F_p\). For \(i=0,\ldots,n-1\), the two moves are:
\[
\begin{array}{ll}
  \text{Step }2i:   & \text{apply }x_i\text{ turns};\\
  \text{Step }2i+1: & \text{apply the push }(y_{2i},y_{2i+1}).
\end{array}
\]
Only when \(p=2\), the solver also supplies an initial push \(y_{\mathrm{init}}\in V\), applied before step \(0\). Furthermore, these two instructions are defined as follows. 
\medskip 

\textbf{Push.}
A push is a pair \((r,c)\in \mathbb{F}_p^2\). It moves the piece from \((a,b)\) to
\[
    (a+r \bmod p,\; b+c \bmod p).
\]

\textbf{Turn.}
For odd primes \(p\), a turn follows one fixed arrow from the current cell. For $(0,0)$ it does uniquely map it to the same cell,  $(0,0)\mapsto (0,0)$. For all other cells $(a,b)$ a turn generates successive entries by
\[
    (a,b)\longmapsto(ra+dsb,\;sa+rb)\pmod p.
\]
Here \(d\) is the smallest positive nonsquare modulo \(p\). To find \(r,s\), try pairs \((u,v)\in\{0,\ldots,p-1\}^2\) in lexicographic order in place of \((r,s)\) in this formula. Starting at cell \((1,0)\), keep the first pair that visits every nonzero cell before returning to \((1,0)\). With that pair, the cell reached after \(p-1\) updates from \((1,0)\) is \((r,s)\). 

For  $p=2$, one turn maps $(a,b)$ to $R(a,b)=(b,a+b)$, with addition modulo $2$.

\medskip

\textbf{Validity.} Let
\(t=|x|\bmod(p+1)\). For a cell \((a,b)\), define
\[
    J(a,b)=
    \begin{cases}
        (a,-b)  & \text{if \(p\) is odd},\\
        (a+b,b) & \text{if \(p=2\)},
    \end{cases}.
\] 
Writing \(R^t\) for \(t\) applications of the turn rule, the forbidden line is
\[
    \ell_t=\{(a,b)\in\mathbb F_p^2 : R^t(J(a,b))=(a,b)\}.
\]
On input \(x\), return any push sequence \(y\) whose final position \(z\) lies outside \(\ell_t\); equivalently, \((x,y)\in\mathcal R_p\) if and only if \(z\notin\ell_t\).
\end{definition}

\medskip
Finally, we can define a parallel repeated version of this problem.
\begin{definition}[\(k\)-fold rotating-board search \(\mathcal R_{p,k}\)]
\label{def:repeated-search}
Fix \(k\geq 1\). The input is a tuple \(X=(x^{(1)},\ldots,x^{(k)})\)
of \(k\) turn strings of length \(n\), one for each board.
The output is a tuple \(Y=(y^{(1)},\ldots,y^{(k)})\) of push sequences
as in Definition~\ref{def:search}. The solver sees all \(k\) input
strings and may use all of them to choose any push.

The output is valid if and only if every board wins on its own input:
\[
  (X,Y)\in\mathcal R_{p,k}
  \quad\Longleftrightarrow\quad
  (x^{(j)},y^{(j)})\in\mathcal R_p
  \quad\text{for every }j=1,\ldots,k.
\]
\end{definition}

\subsection{Algebraic forms of the winning predicate}\label{sec:predicate}
We now express the winning condition of the board game algebraically for an arbitrary input. This formulation will be used to establish the quantum upper bounds and the classical lower bounds.

\smallskip
Fix one input \(x=(x_0,\ldots,x_{n-1})\) and one proposed output in Definition~\ref{def:search}. Write \(P_i=(y_{2i},y_{2i+1})\) for the push immediately after instruction \(x_i\). Put \(q=p+1\), \(s_0=0\), and \(s_j=\sum_{h=0}^{j-1}x_h\bmod q\) for \(1\le j\le n\). Thus \(t=s_n\) is the total number of turns modulo \(q\). Let \(z_j\) be the position after the first \(j\) instructions and their pushes. A turn acts before its push:
\begin{equation}\label{eq:predicate-walk}
 z_{i+1}=R^{x_i}z_i+P_i \qquad(0\le i<n).
\end{equation}
At \(p=2\), \(z_0=y_{\mathrm{init}}\); otherwise \(z_0=(0,0)\). The forbidden line consists of those final cells \(z\) for which \(R^tJ(z)=z\).

\paragraph{The binary board: four names for four cells.}
A cell on this board is a pair of bits. We now give each cell a name that lets us calculate a turn by multiplication. Introduce a symbol \(\omega\) and name the cell \((a,b)\) by \(a+b\omega\):
\[
\begin{array}{c|cccc}
 \text{board cell }(a,b)&(0,0)&(1,0)&(0,1)&(1,1)\\
 \hline
 \text{field element }a+b\omega&0&1&\omega&1+\omega
\end{array}
\]

To calculate with these labels, add their coefficients modulo \(2\), just as for a push. For multiplication, use the rule \(\omega^2=1+\omega\). Thus multiplying by \(\omega\) cycles through \(1\to\omega\to1+\omega\to1\) and fixes \(0\), exactly as a turn does. This arithmetic gives the field \(\mathbb F_4\). Its standard notation, \(\mathbb F_2[X]/(X^2+X+1)\), means that we use polynomials with bit coefficients and keep only their remainders modulo \(X^2+X+1\). The symbol \(\omega\) denotes the remainder of \(X\).

For any cell \(z=a+b\omega\),
\[
 \omega z=b+(a+b)\omega,\qquad
 z^2=(a+b)+b\omega .
\]
The first formula sends \((a,b)\) to \((b,a+b)\): multiplication by \(\omega\) is exactly one turn. The second sends \((a,b)\) to \((a+b,b)\): squaring is exactly the map \(J\) in the final-position test. Thus one instruction and its push send \(z\) to \(\omega^{x_i}z+P_i\), where \(P_i=y_{2i}+y_{2i+1}\omega\).

\begin{proposition}[Winning on the binary board]\label{prop:predicate-binary}
Let \(p=2\) and write the final cell as \(z_n=(a,b)\). For \(t=0,1,2\), the respective winning conditions are \(b=1\), \(a+b=1\), and \(a=1\), with addition modulo two. Equivalently, in \(\mathbb F_4\) the output wins if and only if
\begin{equation}\label{eq:bin}
 \omega^t y_{\mathrm{init}}+y_{\mathrm{init}}^2+
 \sum_{i=0}^{n-1}
 \left(\omega^{t-s_{i+1}}P_i+\omega^{s_{i+1}}P_i^2\right)
 =\omega^{2t}.
\end{equation}
Here \(y_{\mathrm{init}}\) also denotes the field element naming the initial push.
\end{proposition}

\begin{proof}
First test a given final cell. Applying \(J\) and then \(t\) turns gives the following three possibilities:
\[
\begin{array}{c|c|c|c}
 t&R^tJ(a,b)&\text{forbidden: result equals }(a,b)&\text{winning}\\
 \hline
 0&(a+b,b)&b=0&b=1\\
 1&(b,a)&a=b&a+b=1\\
 2&(a,a+b)&a=0&a=1
\end{array}
\]
In field notation, the final cell \(z=z_n\) is forbidden exactly when \(z=\omega^t z^2\). Multiplying by \(\omega^t\) on both ends, this says that \(\omega^t z\) equals its own square. Thus, the winning condition is
\[
  \omega^t z+(\omega^t z)^2=1.
\]
Dividing by \(\omega^t\) and using \(\omega^3=1\) gives
\[
  z+\omega^t z^2=\omega^{2t}.
\]

It remains to express \(z\) in terms of the pushes. By \Cref{eq:predicate-walk}, each instruction multiplies every previous contribution by \(\omega^{x_i}\) before adding \(P_i\). The initial push therefore sees all \(t\) turns. The push \(P_i\) sees only the turns from instructions \(i+1,\ldots,n-1\), whose sum is
\(t-s_{i+1}\) modulo \(3\). Hence
\[
 z=\omega^t y_{\mathrm{init}}+
      \sum_{i=0}^{n-1}\omega^{t-s_{i+1}}P_i .
\]
In particular the last push has coefficient \(1\). On squaring the sum there are no cross terms, since \(1+1=0\). In \(\omega^t z^2\) the coefficient of \(y_{\mathrm{init}}^2\) is \(\omega^{3t}=1\); the coefficient of \(P_i^2\) is
\(\omega^{t+2(t-s_{i+1})}=\omega^{s_{i+1}}\), since exponents are taken modulo \(3\). Substitution gives~\Cref{eq:bin}.
\end{proof}

\paragraph{The odd-prime board.}
Let \(p\) be odd and \(\delta\) the least positive nonsquare modulo \(p\). Name the cell \((a,b)\) by \(a+b\theta\), where coefficients are now calculated modulo \(p\) and multiplication uses \(\theta^2=\delta\). These elements form the field \(F=\mathbb F_p[X]/(X^2-\delta)\), with \(\theta\) the remainder of \(X\). Let \(\gamma=u+v\theta\)
correspond to the pair \((u,v)\) used to construct the turn: multiplication by \(\gamma\) sends \((a,b)\) to \((ua+\delta vb,va+ub)\). Its powers visit all nonzero cells, so \(\gamma\) has order \(p^2-1\). The cell reached after \(p-1\) such updates from \((1,0)\) is \(\zeta=\gamma^{p-1}=r+s\theta\). Thus the game turn is \(R(z)=\zeta z\), of order \(q=p+1\).

Write \(L(z)=z^p\). Since \(\theta^p=-\theta\), for \(z=a+b\theta\) we have \(L(z)=a-b\theta\). Thus \(L\) is exactly the board map \(J(a,b)=(a,-b)\). To check whether the final cell is valid, use the input sum \(t\) to select the forbidden line \(\ell_t\). Let \((a,b)\) be a nonzero direction of that line and \((c,e)\) the final cell. Define
\[
  \Omega\bigl((a,b),(c,e)\bigr)=bc-ae.
\]
If \(\Omega=0\), the final cell lies on the forbidden line and the output is invalid. If \(\Omega\ne0\), the final cell lies off the line and the output is valid.

\begin{proposition}[Winning on an odd-prime board]\label{prop:predicate}
Let \(p\) be odd, and let \(t\in\{0,\ldots,p\}\) be the remainder of the input sum modulo \(p+1\). The direction of the forbidden line is \(\gamma^{pt}\). Thus the output wins if and only if
\begin{equation}\label{eq:odd}
  \Omega\!\left(\gamma^{pt},
    \sum_{i=0}^{n-1} R^{\,t-s_{i+1}}P_i\right)\ne 0 .
\end{equation}
\end{proposition}

\begin{proof}
The sum in \Cref{eq:odd} is the final cell \(z_n\). Indeed, the piece starts at zero, and each push \(P_i\) is affected only by the turns that come after it. Their sum is \(t-s_{i+1}\) modulo \(p+1\).

It remains to identify the forbidden line. By the board rule, a cell \(z\) is forbidden when \(R^tJ(z)=z\). Since \(J(z)=z^p\) and one turn multiplies by \(\gamma^{p-1}\), this condition is
\[
  \gamma^{(p-1)t}z^p=z.
\]
To see which cells satisfy it, write \(z=c\gamma^{pt}\). This is possible for every cell, since \(\gamma^{pt}\ne0\). Now \((\gamma^{pt})^p=\gamma^t\), because \(\gamma^{p^2-1}=1\).
Hence the left-hand side becomes
\[
  \gamma^{(p-1)t}(c\gamma^{pt})^p
  =c^p\gamma^{(p-1)t}\gamma^t
  =c^p\gamma^{pt}.
\]
This equals \(z=c\gamma^{pt}\) exactly when \(c^p=c\), that is, when \(c\in\mathbb F_p\). Thus the forbidden line is
\begin{equation}\label{eq:lines}
  \ell_t=\{\,c\gamma^{pt}:c\in\mathbb F_p\,\}.
\end{equation}

Since \(\gamma^{pt}\ne0\), the determinant \(\Omega(\gamma^{pt},z_n)\) vanishes exactly when \(z_n\) is a scalar multiple of \(\gamma^{pt}\). These multiples are precisely the cells of \(\ell_t\). Thus the output wins exactly when \(\Omega(\gamma^{pt},z_n)\ne0\).
\end{proof}

\section{Mastering board games with quantum circuits}\label{sec:quantum}

For each fixed prime $p$, we give an exact, constant-depth quantum solver of linear size for the rotating-board game. We begin with the circuit architecture shared by the binary and odd-prime solvers: a chain of gate-teleportation gadgets. The gates being teleported implement the turns. The measurements that join the gadgets give the labels of the Pauli corrections, which we report as pushes rather than undoing the corrections.

We then derive the teleportation rules for qubits and qudits and specify the turn gates and closing measurement for each solver. The binary solver starts with a differentiated gate to be teleported and closes the chain with a Bell measurement, while the odd-prime solver uses a different endpoint measurement. In both cases, the closing measurement supplies the final push and ensures that every outcome of nonzero probability gives a winning sequence of pushes.

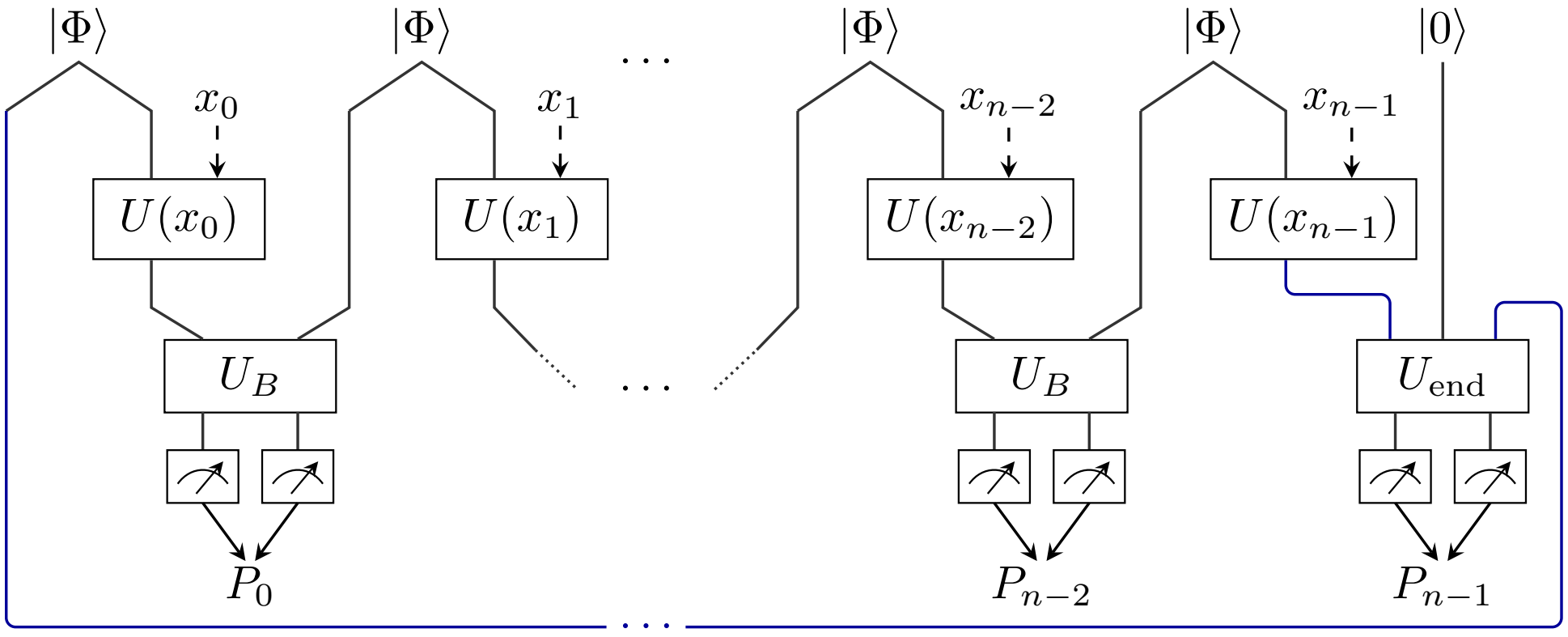
\begin{figure}[htbp]
\centering
\resizebox{.80\linewidth}{!}{%
\begin{tikzpicture}[x=1cm,y=1cm,font=\small,
  register/.style={draw=black!80,semithick},
  control/.style={->,>=stealth,dashed,semithick},
  readout/.style={->,>=stealth,semithick},
  gate/.style={draw,fill=white,minimum width=1.30cm,minimum height=5.5mm},
  outerwire/.style={register,draw=blue!60!black},
  pics/meter/.style={code={
    \draw[fill=white] (-.27,-.20) rectangle (.27,.20);
    \draw (-.19,-.055) .. controls (-.09,.085) and (.09,.085) .. (.19,-.055);
    \draw[->,>=stealth] (-.05,-.13) -- (.155,.115);
  }}]
  \def\gapx{4.3}
  \foreach \site/\pos/\idx in {0/0/0,1/2.6/1,2/6.0/{n-2},3/8.6/{n-1}}{
    \node[above,inner sep=1.5pt] at (\pos,2.96) {\(|\Phi\rangle\)};
    \coordinate (idle\site) at (\pos-.55,2.59);
    \node[gate] (turn\site) at (\pos+.76,1.77) {\(U(x_{\idx})\)};
    \draw[register] (idle\site) -- (\pos,2.96) -- (\pos+.55,2.59)
      -- ([xshift=-2.1mm]turn\site.north);
    \node[inner sep=1.5pt] (input\site) at (\pos+1.05,2.64) {\(x_{\idx}\)};
    \draw[control] (input\site.south) -- ([xshift=2.9mm]turn\site.north);
  }
  \node at (\gapx,2.96) {\(\cdots\)};
  \foreach \site/\nextsite/\midpos/\idx in {0/1/1.3/0,2/3/7.3/{n-2}}{
    \node[gate] (bell\site) at (\midpos,.58) {\(U_B\)};
    \draw[register] ([xshift=-2.1mm]turn\site.south) -- (\midpos-.75,1.10)
      -- ([xshift=-3.6mm]bell\site.north);
    \draw[register] (idle\nextsite) -- (\midpos+.75,1.10)
      -- ([xshift=3.6mm]bell\site.north);
    \node[below,inner sep=1pt] (push\site) at (\midpos,-.82) {\(P_{\idx}\)};
    \foreach \offset in {-.36,.36}{
      \draw[register] (\midpos+\offset,.31) -- (\midpos+\offset,.02);
      \pic at (\midpos+\offset,-.18) {meter};
      \draw[readout] (\midpos+\offset,-.38) -- ([xshift=\offset mm]push\site.north);
    }
  }
  \draw[register] ([xshift=-2.1mm]turn1.south) -- (3.15,1.10) -- (3.46,.78);
  \draw[register,densely dotted] (3.46,.78) -- (3.78,.48);
  \node at (\gapx,.48) {\(\cdots\)};
  \draw[register,densely dotted] (4.82,.48) -- (5.14,.78);
  \draw[register] (5.14,.78) -- (5.45,1.10) -- (idle2);
  \def\endx{10.34}
  \node[above,inner sep=1.5pt] (ancilla) at (\endx,2.96) {\(|0\rangle\)};
  \node[gate] (endunitary) at (\endx,.58) {\(U_{\mathrm{end}}\)};
  \draw[register] (ancilla.south) -- (endunitary.north);
  \draw[outerwire,rounded corners=2pt] ([xshift=-2.1mm]turn3.south)
    -- (9.15,1.20) -| ([xshift=-4mm]endunitary.north);
  \draw[outerwire,rounded corners=2pt] (idle0) -- (-.55,-1.32) -- (\gapx-.30,-1.32);
  \node[text=blue!60!black] at (\gapx,-1.32) {\(\cdots\)};
  \draw[outerwire,rounded corners=2pt] (\gapx+.30,-1.32) -- (11.24,-1.32)
    -- (11.24,1.14) -| ([xshift=4mm]endunitary.north);
  \node[below,inner sep=1pt] (lastpush) at (\endx,-.82) {\(P_{n-1}\)};
  \foreach \offset in {-.36,.36}{
    \draw[register] ([xshift=\offset cm]endunitary.south) -- (\endx+\offset,.02);
    \pic at (\endx+\offset,-.18) {meter};
    \draw[readout] (\endx+\offset,-.38) -- ([xshift=\offset mm]lastpush.north);
  }
\end{tikzpicture}}
\caption{The odd-prime circuit. At each join, \(U_B\) maps the Bell basis to the computational basis, so the two meter readings give the coordinates of \(P_i\). The endpoint unitary \(U_{\mathrm{end}}\) acts on the output port of the last pair (register \(1\)), the input port of the first pair (register \(2\)), and one extra qudit prepared in
\(|0\rangle_3\). The two meters read registers \(1\) and \(2\) in the computational basis and give the coordinates of \(P_{n-1}\); register \(3\) is not measured. All readouts are parallel. On the binary board, prepend one EPR pair with a fixed gate on its right register. That register joins the untouched register of the \(x_0\) pair to give the initial push \(y_{\mathrm{init}}\); the extra pair's left register goes to the endpoint instead. The binary endpoint uses a Bell measurement and needs no third register.}
\label{fig:quantum-board-chain}
\end{figure}

\paragraph{The teleportation chain.}
The input tells us how many turns to take at each instruction. Our circuit must supply the missing pushes so that the piece finishes off the forbidden line. Figure~\ref{fig:quantum-board-chain} shows how it does this for odd primes without playing the game one move at a time.

Read the circuit from top to bottom. First, for each instruction $x_i$, we prepare an entangled pair (an EPR pair). The two wires leaving the box represent its two registers. The input $x_i$ selects the unitary on the right wire: this gate encodes the prescribed turns. The left register is untouched. All pairs are prepared independently, and all selected gates act in parallel.

Next, follow the two wires entering the first Bell measurement. One has passed through the gate for $x_0$; the other is the untouched wire of the $x_1$ pair. By teleportation, this measurement joins the two gates with a displacement between them. The outcome identifies the displacement, which gives the push $P_0$ after the $x_0$ turns and before the $x_1$ turns. Each neighbouring pair of instructions gives a push in the same way. The endpoint measurement acts on the two remaining registers and an ancilla and supplies the final push $P_{n-1}$. All measurements act on disjoint registers and can be performed in parallel. 

\subsection{Combining gate states by teleportation}\label{sec:joining}

Consider two consecutive gates \(A\) and \(B\). We would like to apply \(A\), then a push, then \(B\). Gate teleportation lets us prepare the two gates on separate entangled pairs and join them by a Bell measurement~\cite{gottesman1999demonstrating}. If the measurement outcome is \(v\), the two remaining registers carry the product \(B D_v A\), where \(D_v\) is the displacement labeled by \(v\) ~\cite{bennett1993teleporting}. Reading from right to left, the displacement is exactly where the push belongs. We now make this joining rule precise.

Let \(d\) be the dimension of one register, with computational basis \(\ket{0},\ldots,\ket{d-1}\). For each gate we prepare two registers in the EPR state
\[
  \ket{\Phi}_{o,i}=\frac{1}{\sqrt d}
  \sum_{b=0}^{d-1}\ket b_o\ket b_i .
\]
We call the register on which the gate acts its \emph{output port} \(o\), and the register left untouched its \emph{input port} \(i\). Applying a unitary \(A\) to the output port gives the \emph{gate state}
\[
  \ket A_{o,i}=(A\otimes I)\ket{\Phi}_{o,i}
  =\frac{1}{\sqrt d}\sum_{b=0}^{d-1} A\ket b_o\otimes\ket b_i .
\]
Thus the input port records a basis label \(b\), while the output port carries \(A\ket b\) in the corresponding term. Both ports are prepared together; the names indicate how we will connect the pairs.

The overlap of two gate states is
\[
  \langle A|B\rangle
  =\frac{1}{d}\sum_{b=0}^{d-1}\bra b A^\dagger B\ket b
  =\frac{1}{d}\tr(A^\dagger B).
\]
This identity tells us which gate states can serve as distinct Bell measurement outcomes. Later, it will also tell us which outcomes of the binary endpoint measurement have probability zero.

For each push label \(v\), let \(D_v\) be its unitary displacement operator. In both constructions there are \(d^2\) such operators, with \(\tr(D_u^\dagger D_v)=0\) for \(u\ne v\) and \(\tr(D_v^\dagger D_v)=d\). By the overlap identity, the \(d^2\) states \(\ket{D_v^\dagger}\) form an orthonormal basis of the two registers. This is the Bell basis we measure: outcome \(v\) means projection onto \(\ket{D_v^\dagger}\).

Now prepare \(\ket A\) on ports \((o_0,i_0)\) and \(\ket B\) on ports \((o_1,i_1)\). To join them, measure \(o_0\) and \(i_1\), in that order, in the Bell basis above. This connects the output of \(A\) to the input of \(B\), leaving \(i_0\) as the input of the combined gate state and \(o_1\) as its output.

\begin{lemma}\label{lem:join}
Let \(A\) and \(B\) be unitaries on a \(d\)-dimensional register, with joint gate state \(\ket A_{o_0,i_0}\otimes\ket B_{o_1,i_1}\). Conditional on outcome \(v\) of a Bell measurement on the output port
\(o_0\) and the input port \(i_1\) in the basis \(\{\ket{D_u^\dagger}_{o_0,i_1}\}_u\), the normalized state of the remaining ports is
\[
  \ket{B D_v A}_{o_1,i_0}.
\]
\end{lemma}

\begin{proof}
Expand the two gate states, using one index for each EPR pair:
\[
  \ket A_{o_0,i_0}
  =\frac1{\sqrt d}\sum_j (A\ket j)_{o_0}\ket j_{i_0},
  \qquad
  \ket B_{o_1,i_1}
  =\frac1{\sqrt d}\sum_k (B\ket k)_{o_1}\ket k_{i_1}.
\]
In the term indexed by \(j,k\), the two measured ports
\((o_0,i_1)\) carry \(A\ket j\) and \(\ket k\), respectively.
For outcome \(v\), their overlap with the Bell state is
\[
  \bra{D_v^\dagger}\bigl(A\ket j\otimes\ket k\bigr)
  =\bra{\Phi}\bigl(D_v A\ket j\otimes\ket k\bigr)
  =\frac1{\sqrt d}\bra k D_v A\ket j .
\]
The first equality takes the adjoint of
\(\ket{D_v^\dagger}=(D_v^\dagger\otimes I)\ket\Phi\);
the second uses the fact that the two labels in \(\ket\Phi\) agree.

The untouched ports carry \(B\ket k\) and \(\ket j\). Multiplying
by the overlap and summing gives their unnormalized state:
\[
  \frac1{d\sqrt d}\sum_j
  \left(B\underbrace{\sum_k\ket k\bra k}_{I}D_v A\ket j\right)_{o_1}
  \ket j_{i_0}
  =\frac1d\ket{B D_v A}_{o_1,i_0}.
\]
Since \(B D_v A\) is unitary, its gate state has norm one.
Normalizing therefore leaves \(\ket{B D_v A}_{o_1,i_0}\).
\end{proof}

\subsection{The binary board: a trace test}\label{sec:binary}

We now specify the gate states and measurements that adapt the teleportation chain in \Cref{fig:quantum-board-chain} to \(p=2\). Applying Lemma~\ref{lem:join}  along the chain shows that the amplitude of each outcome sequence is proportional to a trace. We show that this trace is nonzero exactly when the corresponding push sequence wins.

\paragraph{Board labels and quantum operations.}
As before, we identify each cell \((a,b)\) with the field element \(z=a+b\omega\in\mathbb F_4\), where \(\omega^2=1+\omega\). In this representation, a push adds its label to \(z\), one turn multiplies \(z\) by \(\omega\), and \(J(z)=z^2\).

To connect these board operations to the circuit, let \(X\ket b=\ket{1-b}\), \(Z\ket b=(-1)^b\ket b\), and \(Y=iXZ\). We associate a Pauli operator with each cell:
\[
  \sigma(0)=I,\qquad \sigma(1)=Z,\qquad
  \sigma(\omega)=X,\qquad \sigma(\omega^2)=Y.
\]
With this choice, the product of two Pauli operators is, up to a scalar phase, the Pauli whose label is the sum of their labels. We measure in the Bell basis \(\{\ket{\sigma(v)^\dagger}:v\in\mathbb F_4\}\) and report the outcome \(v=a+b\omega\) as the push \((a,b)\).

It remains to represent the turn \(R\) and the map \(J\) used in the final-position test. For this, we define two single-qubit gates:
\[
  G=\tfrac12\bigl(I-i(X+Y+Z)\bigr),\qquad
  E=(X-Y)/\sqrt2.
\]
Using \(XY=iZ\), \(YZ=iX\), and \(ZX=iY\), we obtain the following actions by conjugation:
\[
  G:(X,Y,Z)\longmapsto(Y,Z,X),\qquad
  E:(X,Y,Z)\longmapsto(-Y,-X,-Z).
\]
Thus conjugation by \(G\) implements one turn on the Pauli labels: it multiplies each label by \(\omega\). For example, \(GZG^\dagger=X\) takes the label \(1\) to \(\omega\). Conjugation by \(E\) fixes the label \(1\) and exchanges \(\omega\) and \(\omega^2\), since signs do not affect Pauli labels. It therefore implements \(J(z)=z^2\).

We also have \(E^2=I\), \(G^3=-I\), and \(EGE=G^{-1}\). The first identity follows from \(XY+YX=0\), and the second from \((X+Y+Z)^2=3I\). For the third, conjugation by \(E\) sends \(X+Y+Z\) to \(-(X+Y+Z)\), so \(EGE=G^\dagger=G^{-1}\).

\paragraph{Construction.}
For each instruction \(x_i\), let \(U(x_i)=G^{x_i}\). Prepare the fixed gate state \(\ket{E}\) and the \(n\) instruction states \(\ket{U(x_i)}\) in parallel. Their order in the chain is
\[
  \ket{E},\quad \ket{U(x_0)},\quad \ket{U(x_1)},\quad
  \ldots,\quad \ket{U(x_{n-1})}.
\]
At each join, measure the output register of one pair together with the input register of the next. Measure the two remaining registers together as well. All measurements use the Pauli Bell basis and act on disjoint registers, so they take place in parallel. Their labels give the pushes in the following order:
\begin{itemize}
  \item The join between \(\ket{E}\) and \(\ket{U(x_0)}\) gives
        \(y_{\mathrm{init}}\), the push before the first instruction.
  \item For \(0\le i<n-1\), the join between \(\ket{U(x_i)}\) and
        \(\ket{U(x_{i+1})}\) gives \(P_i=(y_{2i},y_{2i+1})\),
        the push after instruction \(i\).
  \item The endpoint measurement, on the output register of
        \(\ket{U(x_{n-1})}\) and the input register of \(\ket{E}\),
        gives the final push \(P_{n-1}=(y_{2n-2},y_{2n-1})\).
\end{itemize}
When \(n=1\), there is one join and one endpoint measurement. They give \(y_{\mathrm{init}}\) and \(P_0\), respectively.

\medskip
The endpoint is a Bell measurement, so the amplitude of each transcript is a trace. The following lemma identifies which traces are nonzero.
\begin{lemma}[Binary endpoint trace]\label{lem:trace}
For \(z\in\mathbb F_4\) and \(t\in\{0,1,2\}\),
\[
 \tr\bigl(\sigma(z)G^tE\bigr)\ne0
 \quad\Longleftrightarrow\quad
 z+\omega^t z^2=\omega^{2t}.
\]
\end{lemma}
\begin{proof}
We check the validity for each value of \(t\).

\noindent\textbf{Case \(t=0\).}
Since \(\sqrt2 E=X-Y\), multiplying by \(\sigma(z)\) and taking the trace gives
\[
\begin{aligned}
  \sqrt2\,\tr(IE) &= \tr(X-Y)=0, &
  \sqrt2\,\tr(ZE) &= \tr(iY+iX)=0,\\
  \sqrt2\,\tr(XE) &= \tr(I-iZ)=2, &
  \sqrt2\,\tr(YE) &= \tr(-iZ-I)=-2.
\end{aligned}
\]
Thus \(\tr(\sigma(z)E)\ne0\) exactly for \(z=\omega,\omega^2\), the labels of \(X,Y\). The field equation is \(z+z^2=1\). For \(z=0,1\), the left side is zero. For \(z=\omega,\omega^2\), it is \(\omega+\omega^2=1\). Hence the two tests agree.

\smallskip
\noindent\textbf{Case \(t=1\).}
Using \((X+Y+Z)(X-Y)=i(X+Y-2Z)\), we obtain
\[
  \sqrt2 GE
  =\tfrac12\bigl(I-i(X+Y+Z)\bigr)(X-Y)
  =\tfrac12\bigl((X-Y)+(X+Y-2Z)\bigr)=X-Z.
\]
Multiplying by \(\sigma(z)\) and taking the trace gives
\[
\begin{aligned}
  \sqrt2\,\tr(I GE) &= \tr(X-Z)=0, &
  \sqrt2\,\tr(Z GE) &= \tr(iY-I)=-2,\\
  \sqrt2\,\tr(X GE) &= \tr(I+iY)=2, &
  \sqrt2\,\tr(Y GE) &= \tr(-iZ-iX)=0.
\end{aligned}
\]
Thus \(\tr(\sigma(z)GE)\ne0\) exactly for \(z=1,\omega\), the labels of \(Z,X\). The field equation is
\(z+\omega z^2=\omega^2\). At \(z=1,\omega\), the left side is \(1+\omega=\omega^2\) and \(\omega+\omega^3=\omega^2\), respectively. At \(z=0\) it is zero, and at \(z=\omega^2\) it is \(\omega^2+\omega^2=0\). Hence the two tests agree.

\smallskip
\noindent\textbf{Case \(t=2\).}
Multiplying \(\sqrt2 GE=X-Z\) by \(G\) on the left and using
\((X+Y+Z)(X-Z)=i(2Y-X-Z)\), we obtain
\[
  \sqrt2 G^2E
  =\tfrac12\bigl(I-i(X+Y+Z)\bigr)(X-Z)
  =\tfrac12\bigl((X-Z)+(2Y-X-Z)\bigr)=Y-Z.
\]
Multiplying by \(\sigma(z)\) and taking the trace gives
\[
\begin{aligned}
  \sqrt2\,\tr(I G^2E) &= \tr(Y-Z)=0, &
  \sqrt2\,\tr(Z G^2E) &= \tr(-iX-I)=-2,\\
  \sqrt2\,\tr(X G^2E) &= \tr(iZ+iY)=0, &
  \sqrt2\,\tr(Y G^2E) &= \tr(I-iX)=2.
\end{aligned}
\]
Thus \(\tr(\sigma(z)G^2E)\ne0\) exactly for \(z=1,\omega^2\), the labels of \(Z,Y\). The field equation is
\(z+\omega^2z^2=\omega^4=\omega\). At \(z=1,\omega^2\), the left side is \(1+\omega^2=\omega\) and \(\omega^2+1=\omega\), respectively. At \(z=0\) it is zero, and at \(z=\omega\) it is \(\omega+\omega^4=0\). Hence the two tests agree in the last case.
\end{proof}

Finally we show that this construction renders circuits that never output invalid sequences of pushes for any possible list of turns provided as input, solving our rotating-board problem for $p=2$.

\begin{theorem}[Exact Clifford+\(T\) solver for the binary board]
\label{thm:binary-board-solver}
There is a polynomial-time uniform family \((C_n)_{n\geq 1}\) of \(\QNC^0\) circuits over the gate set Clifford+$T$ such that each \(C_n\) has size \(O(n+1)\) and solves \(\mathcal R_2\) with probability one on every input of length \(n\).
\end{theorem}

\begin{proof}
Fix an input \(x=(x_0,\ldots,x_{n-1})\) and a proposed transcript \((y_{\mathrm{init}},P_0,\ldots,P_{n-1})\). By Lemma~\ref{lem:join}, the join between the fixed gate \(E\) and the first instruction gate inserts \(\sigma(y_{\mathrm{init}})\) between them. The join after instruction \(i\) inserts \(\sigma(P_i)\) after \(G^{x_i}\). There are \(n\) such joins in total, each contributing a factor of \(1/2\). The endpoint measurement supplies the last label \(P_{n-1}\): by the gate-state inner product, its amplitude is one half of the trace with \(\sigma(P_{n-1})\) on the left. Thus the amplitude of the complete transcript is
\[
  \frac{1}{2^{n+1}}\,
  \tr\!\left(
    \sigma(P_{n-1})G^{x_{n-1}}
    \cdots
    \sigma(P_0)G^{x_0}
    \sigma(y_{\mathrm{init}})E
  \right).
\]
There is one factor \(\sigma(P_i)G^{x_i}\) per instruction. Reading from right to left, the initial push comes before the first turn, and each \(P_i\) comes after the turn prescribed by \(x_i\). We analyse the joins in chain order only to calculate this amplitude. The measurements themselves have fixed bases, act on disjoint registers, and take place in parallel without adaptation or postselection.

To identify the final cell in this expression, consider a Pauli \(\sigma(v)\) followed by \(h\) turns. Moving the Pauli to the left of those turns gives $G^h\sigma(v)=\bigl(G^h\sigma(v)(G^h)^\dagger\bigr)G^h$. The Pauli in parentheses has label \(\omega^h v\). Thus the initial
push acquires the label \(\omega^t y_{\mathrm{init}}\), since it precedes all the turns. The push \(P_i\), in contrast, precedes only the turns in instructions \(i+1,\ldots,n-1\). Their sum is \(t-s_{i+1}\) modulo \(3\), so its label becomes \(\omega^{t-s_{i+1}}P_i\). In particular, the last push is unchanged because \(s_n=t\).

Multiplying the Paulis on the left adds their labels, up to a scalar phase. The resulting label is therefore the final cell of the walk,
\[
z_n=\omega^t y_{\mathrm{init}}+\sum_{i=0}^{n-1}\omega^{t-s_{i+1}}P_i.
\]
The turn gates left on the right combine to \(G^t\) up to a sign, since \(G^3=-I\). Hence the operator in the trace is \(\sigma(z_n)G^tE\) up to a scalar phase. This phase does not affect
whether the amplitude vanishes. By Lemma~\ref{lem:trace}, the
transcript therefore has positive probability exactly when
\[
  z_n+\omega^t z_n^2=\omega^{2t}.
\]

By Proposition~\ref{prop:predicate-binary}, the condition \(z_n+\omega^t z_n^2=\omega^{2t}\) is equivalent to the winning predicate~\Cref{eq:bin} for the reported pushes. Thus a transcript
has positive probability if and only if its push sequence wins. In particular, the circuit returns a valid answer with probability one on every input.

\medskip
\noindent\emph{Finite gate-set implementation.}
Prepare each EPR pair from \(\ket{00}\) using \(\mathsf{H}\) and $\mathsf{CNOT}$. On the
output register of the fixed pair, apply \(E\); on the output register
of instruction pair \(i\), apply \(G^{x_i}\), controlled by the input
symbol \(x_i\). The three legal control values select \(I,G,G^2\),
respectively, and the unused value selects \(I\). For the Bell
measurements, define the unitary \(U_{\mathrm{B}}\) by
\[
  U_{\mathrm{B}}\ket{a,b}
  =\ket{\sigma(a+b\omega)^\dagger},
  \qquad a,b\in\{0,1\}.
\]
Thus \(U_{\mathrm{B}}\) maps the computational basis to the labelled Bell basis. The circuit applies \(U_{\mathrm{B}}^\dagger\) before readout, so the Bell outcome labelled \(a+b\omega\) is read directly as the push \((a,b)\). The fixed gate \(E\), the controlled instruction gate, and \(U_{\mathrm{B}}^\dagger\) all have entries in \(\mathbb Z[1/\sqrt{2},i]\). By Giles and Selinger~\cite{giles2013exact}, each therefore has an exact implementation over \(\{\mathsf{H},\mathsf{T},\mathsf{\mathrm{CNOT}}\}\)
using clean ancillas. These fixed, constant-size circuits run in parallel across the preparation sites and then across the disjoint measurement pairs, giving depth \(O(1)\) and size \(O(n+1)\). Given \(1^n\), a deterministic classical algorithm lists their gates and wire indices in polynomial time. The circuit uses one copy of the input, no advice or unbounded fanout, and only final computational-basis measurements.
\end{proof}

\begin{corollary}[Parallel binary boards]\label{cor:binary-board-repetition}
For every \(k\geq 1\), there is a polynomial-time uniform family \((C_{n,k})_{n\geq 1}\) of \(\QNC^0\) circuits over the gate set Clifford+$T$ such that each \(C_{n,k}\) has size \(O(k(n+1))\) and solves \(\mathcal R_{2,k}\) with probability one on every input consisting of \(k\) boards of length \(n\). The circuit depth is independent of both \(n\) and \(k\).
\end{corollary}

\begin{proof}
Apply Theorem~\ref{thm:binary-board-solver} on disjoint registers to each of the \(k\) input rows and return the \(k\) resulting push lists. Each list includes its row's initial push, and each row wins with probability one. This is the success condition of Definition~\ref{def:repeated-search}. The copies run in parallel, so only the size is multiplied by \(k\).
\end{proof}

\subsection{Odd primes: a measurement that excludes the forbidden line}
\label{sec:odd}

For each odd prime $p$, we use the circuit shown in \Cref{fig:quantum-board-chain}, with one gate state per instruction. As on the binary board, a Bell measurement between consecutive gate states supplies the push between their turns. The difference is how we obtain the final push: we use an endpoint measurement that depends only on \(p\) and never reports a push that would leave the piece on the forbidden line.

\paragraph{Board labels and quantum operations.}
Fix an odd prime \(p\). We use the board labels of Proposition~\ref{prop:predicate}: a cell is a vector in \(V=\mathbb F_p^2\), identified with an element of \(\mathbb F_{p^2}\). One turn is \(R(z)=\gamma^{p-1}z\), and \(J(z)=z^p\), or \(J(a,b)=(a,-b)\) in board coordinates.

\medskip
\noindent\textit{Pushes.} To represent pushes, use a \(p\)-level register with computational basis \(\{\ket j:j\in\mathbb F_p\}\). Write \(\eta=\exp(2\pi i/p)\), and define
\[
  X\ket j=\ket{j+1},\qquad Z\ket j=\eta^j\ket j,\qquad
  D(a,b)=\eta^{ab/2}X^aZ^b .
\]
The operator \(D(a,b)\) is the displacement labelled by the push \((a,b)\). Here \(1/2\) in a field exponent means the inverse of \(2\) modulo \(p\). Since \(Z^bX^{a'}=\eta^{ba'}X^{a'}Z^b\), multiplying two displacements adds their labels:
\begin{equation}\label{eq:weyl}
  D(u)D(v)=\eta^{\Omega(u,v)/2}D(u+v),
  \qquad D(v)^\dagger=D(-v).
\end{equation}

The operators also satisfy \(\tr(D(u)^\dagger D(v))=p\,\mathbf 1_{u=v}\). Indeed, a nonzero shift has zero diagonal, and a nontrivial power of \(Z\) has trace zero because \(\sum_{j=0}^{p-1}\eta^{cj}=0\) for \(c\ne0\). Consequently the gate states \(\{\ket{D(v)^\dagger}:v\in V\}\) form a Bell basis \cite{werner2001all}. With this labelling, the teleportation correction associated with outcome \(v\) in Lemma~\ref{lem:join} is exactly the displacement \(D(v)\), which represents the push \(v\).

\medskip
\noindent\textit{Turns.} To represent a turn, start from the board's coordinate rule
\[
  R(a,b)=(ra+\beta b,\,sa+rb),\qquad \beta=ds,
\]
where \(d,r,s\) are the fixed constants of the board. The determinant is \(r^2-\beta s=1\), since the turn multiplier \(\gamma^{p-1}\) has norm \(\gamma^{p^2-1}=1\). In particular \(\beta\ne0\): otherwise \(s=0\) and \(R=\pm I\), whereas one turn has order \(p+1>2\) (See Definition~\ref{def:search}).

Here is an explicit one-qudit gate for this turn. Put \(g=r/\beta\) in \(\mathbb F_p\), and define
\[
  H_p\ket j=\frac1{\sqrt p}\sum_{k\in\mathbb F_p}\eta^{jk}\ket k,
  \qquad S_p\ket j=\eta^{j^2/2}\ket j,\qquad
  M_\beta\ket j=\ket{\beta j}.
\]
These are the Fourier gate, a quadratic phase gate, and a permutation of the basis states, respectively. Define the turn gate by
\[
  U=S_p^g M_\beta H_p^\dagger S_p^g .
\]
For example, on the \(p=3\) board the turn is \(R(a,b)=(b,-a)\). Thus \(r=0\), \(\beta=1\), and the formula gives simply \(U=H_3^\dagger\): one board turn is represented by the inverse qutrit Fourier gate.

\medskip
To verify the formula for every odd prime, track a displacement \(D(a,b)\) through the four gates. Conjugation by \(S_p^g\) sends \(D(a,b)\) to \(D(a,b+ga)\): on \(\ket j\), the added phase exponent is \(g((j+a)^2-j^2)/2=gaj+ga^2/2\). The Fourier formula gives \(H_p^\dagger XH_p=Z^{-1}\) and \(H_p^\dagger ZH_p=X\), so
\[
  H_p^\dagger D(a,b)H_p
  =\eta^{ab/2}Z^{-a}X^b
  =\eta^{-ab/2}X^bZ^{-a}=D(b,-a).
\]
Finally, \(M_\beta\) sends \(X\) to \(X^\beta\) and \(Z\) to
\(Z^{1/\beta}\) by conjugation, hence \(D(a,b)\) to
\(D(\beta a,b/\beta)\). All three identities are exact, including
their phases.

Reading the factors of \(U\) from right to left, the successive displacement labels are therefore
\[
\begin{aligned}
  (a,b)&\xrightarrow{S_p^g}(a,b+ga)
        \xrightarrow{H_p^\dagger}(b+ga,-a)\\
       &\xrightarrow{M_\beta}(ra+\beta b,-a/\beta)
        \xrightarrow{S_p^g}
          \bigl(ra+\beta b,\,(r^2-1)a/\beta+rb\bigr).
\end{aligned}
\]
Since \(r^2-1=\beta s\), the last pair is exactly \(R(a,b)\). Thus \(U\) is a Clifford gate and, for every board label \(v\),
\begin{equation}\label{eq:cov}
  U D(v) U^\dagger=D(R(v)).
\end{equation}

Instruction \(x_i\) uses \(U(x_i)=U^{x_i}\), so moving a push through that gate changes its label from \(v\) to \(R^{x_i}v\). Since \(R^{p+1}=I\), the operator \(U^{p+1}\) commutes with both \(Z\) and \(X\). It is therefore diagonal with constant diagonal, so powers of \(U\) may be reduced modulo \(p+1\) up to a global phase.

\paragraph{Construction.}
For an input \(x=(x_0,\ldots,x_{n-1})\), prepare one gate state per instruction, independently and in parallel. Their order in the chain is
\[
  \ket{U(x_0)},\quad \ket{U(x_1)},\quad\ldots,\quad
  \ket{U(x_{n-1})},\qquad U(x_i)=U^{x_i}.
\]
The measurements supply the pushes as follows:
\begin{itemize}
  \item For each \(0\le i<n-1\), measure the output port of
  \(\ket{U(x_i)}\) and the input port of \(\ket{U(x_{i+1})}\), in
  that order, in the Bell basis \(\{\ket{D(v)^\dagger}:v\in V\}\).
  Report the label \(v\) as the push \(P_i=(y_{2i},y_{2i+1})\).
  \item The two remaining ports are the output port of
  \(\ket{U(x_{n-1})}\) (register \(1\)) and the input port of
  \(\ket{U(x_0)}\) (register \(2\)). Append a third qudit in
  \(\ket0\) and apply the endpoint unitary ($U_{end}$) defined below. For
  endpoint label \(h\), computational-basis readout of registers
  \(1,2\) gives the last push \(P_{n-1}=(y_{2n-2},y_{2n-1})=-h\).
  Register \(3\) is not measured.
\end{itemize}
As depicted in \Cref{fig:quantum-board-chain}

\medskip
It remains to define \(U_{\mathrm{end}}\). To see what this last operation must accomplish, fix the internal Bell outcomes. Write \(q=p+1\), \(s_0=0\), \(s_j=(x_0+\cdots+x_{j-1})\bmod q\), and \(t=s_n\). By Lemma~\ref{lem:join}, outcome \(P_i\) inserts \(D(P_i)\) immediately after \(U^{x_i}\). Moving it past the remaining turn gates by~\Cref{eq:cov} changes its label to \(R^{\,t-s_{i+1}}P_i\). These labels add by~\Cref{eq:weyl}, and
the turn gates combine to \(U^t\) up to phase. Thus the state
entering \(U_{\mathrm{end}}\) is, up to a global phase,
\begin{equation}\label{eq:z}
  \bigl((D(z_*)U^t\otimes I)\ket{\Phi}_{12}\bigr)\otimes\ket0_3,
  \qquad
  z_*=\sum_{i=0}^{n-2}R^{\,t-s_{i+1}}P_i .
\end{equation}
Here \(z_*\) is the board position after the last turn but before the last push. For \(n=1\) there are no internal outcomes and the sum is empty, so \(z_*=0\).

The endpoint receives this state, not the values \(z_*\) and \(t\). If the two meters report the push \(P_{n-1}=-h\), the board ends at \(z_n=z_*+P_{n-1}=z_*-h\). To prove the circuit correct, it therefore suffices to show that, for every possible tuple of internal
outcomes, the endpoint gives probability zero to each push \(-h\) with \(z_*-h\in\ell_t\). Conditioning on the internal outcomes is only for this calculation; the circuit measures disjoint registers in parallel without using one outcome to choose another measurement.

\paragraph{The endpoint measurement.}
Fix an odd prime \(p\). In the computational-basis state
\(\ket j_1\otimes\ket k_2\otimes\ket r_3\), the indices
\(j,k,r\in\mathbb F_p\) label the last output port, the first input
port, and the extra qudit, respectively. For fixed \(j,k\), write
the following three-register product state for each \(\ell\in\mathbb F_p\):
\[
  \ket{B_\ell(j,k)}
  =\ket{2\ell-j-k}_1\otimes\ket{\widehat{\ell}}_2
   \otimes\ket{(j-k)/2}_3,\qquad
  \ket{\widehat{\ell}}
  =\frac1{\sqrt p}\sum_{c\in\mathbb F_p}\eta^{c\ell}\ket c .
\]
The endpoint unitary is defined on computational-basis states by
\begin{equation}\label{eq:odd-endpoint-unitary}
 U_{\mathrm{end}}\ket{j,k,r}
 =\begin{cases}
   \bigl(\ket{B_1(j,k)}-\ket{B_{-1}(j,k)}\bigr)/\sqrt2, & r=0,\\[2pt]
   \bigl(\ket{B_1(j,k)}+\ket{B_{-1}(j,k)}\bigr)/\sqrt2, & r=2,\\[2pt]
   \ket{B_{r-1}(j,k)}, & r\notin\{0,2\}.
 \end{cases}
\end{equation}
In the game, the endpoint receives \(\ket{D(z_*)U^t}_{12}\otimes\ket0_3\), so only the \(r=0\) line of~\Cref{eq:odd-endpoint-unitary} is used. It applies by linearity to every term of the two-register state. After applying \(U_{\mathrm{end}}\), we measure registers \(1\) and \(2\) in the computational basis and report their values as the last push. Register \(3\) is left unmeasured.

\begin{lemma}\label{lem:povm}
For every \(z_*\in\mathbb F_p^2\) and \(t\in\{0,\ldots,p\}\), the endpoint measurement reports a push \(P_{n-1}\) satisfying \(z_*+P_{n-1}\notin\ell_t\) with probability one. Equivalently, for every \(h=(h_1,h_2)\) such that \(z_*-h\in\ell_t\),
\[
  (\bra{-h_1,-h_2}_{12}\otimes I_3)\,U_{\mathrm{end}}
  \bigl(\ket{D(z_*)U^t}_{12}\otimes\ket0_3\bigr)=0 .
\]
\end{lemma}

\begin{proof}
Write \(z_*=(a,b)\). The input to the endpoint unitary is
\[
  \ket{\psi}_{12}\otimes\ket0_3,\qquad
  \ket{\psi}
  =(D(a,b)U^t\otimes I)\ket{\Phi}
  =\sum_{j,k\in\mathbb F_p}\psi_{jk}\ket{j,k},
  \qquad
  \psi_{jk}=\frac{1}{\sqrt p}\bra jD(a,b)U^t\ket k .
\]
We first write the final state in the computational basis. We then substitute the amplitudes \(\psi_{jk}\) and check directly that every losing push has zero amplitude.

\medskip
\emph{The final state.}
Expanding the Fourier states in the \(r=0\) line of~\Cref{eq:odd-endpoint-unitary} gives
\[
  U_{\mathrm{end}}\ket{j,k,0}
  =\frac{1}{\sqrt{2p}}\sum_{c\in\mathbb F_p}
  \left(
    \eta^c\ket{2-j-k,c,(j-k)/2}
    -
    \eta^{-c}\ket{-2-j-k,c,(j-k)/2}
  \right).
\]
Fix an output ket \(\ket{-h_1,-h_2,s}\). In the minus term, its first and third coordinates require
\[
  -2-j-k=-h_1,\qquad (j-k)/2=s.
\]
Thus \(j=h_1/2-1+s\) and \(k=h_1/2-1-s\). In the plus term, the same output coordinates come from \(j+2,k+2\): adding \(2\) to both indices increases their sum by \(4\) and leaves their difference unchanged. Finally, the second coordinate fixes \(c=-h_2\) in both terms. Collecting the coefficients of each output ket therefore gives the full state
\begin{equation}\label{eq:odd-direct-readout}
  \ket{\Psi_{\mathrm{out}}}
  =\frac{1}{\sqrt{2p}}
    \sum_{h_1,h_2,s\in\mathbb F_p}
    \left(
      \eta^{-h_2}\psi_{j+2,k+2}
      -\eta^{h_2}\psi_{jk}
    \right)\ket{-h_1,-h_2,s},
  \qquad
  \begin{aligned}
    j&=h_1/2-1+s,\\
    k&=h_1/2-1-s.
  \end{aligned}
\end{equation}
The meters report the push \((-h_1,-h_2)\), so the final board cell is \((a-h_1,b-h_2)\). We must show that if this cell lies on \(\ell_t\), its coefficient in~\Cref{eq:odd-direct-readout} vanishes for every \(s\).

It remains to substitute the amplitudes \(\psi_{jk}=\bra jD(a,b)U^t\ket k/\sqrt p\) into~\Cref{eq:odd-direct-readout}. We do this by evaluating \(U^t\ket k\).

\medskip
\emph{No turn: \(t=0\).}
Here \(U^0\ket k=\ket k\). Applying the displacement gives
\[
  D(a,b)\ket k=\eta^{b(k+a/2)}\ket{k+a}.
\]
Thus \(\psi_{jk}\) is zero unless \(j=k+a\), and increasing both indices by \(2\) gives
\[
  \psi_{j+2,k+2}=\eta^{2b}\psi_{jk}.
\]
The forbidden line is \(b'=0\), so a losing push satisfies \(b-h_2=0\). For such a push the two terms in the output coefficient cancel:
\[
  \eta^{-h_2}\psi_{j+2,k+2}-\eta^{h_2}\psi_{jk}
  =\bigl(\eta^{-h_2+2b}-\eta^{h_2}\bigr)\psi_{jk}=0.
\]
Thus, when \(t=0\), no output basis state \(\ket{-h_1,-h_2,s}\) with \(h_2=b\) lies in the support of the final state. These are exactly the readings that would move the piece onto the forbidden line, since the second coordinate after the last push is \(b-h_2\).

\medskip
\emph{Half a turn cycle: \(t=(p+1)/2\).}
Here \(R^t=-I\), since one turn multiplies by an element of order
\(p+1\). By~\Cref{eq:cov}, \(U^t\) conjugates \(X\) to \(X^{-1}\)
and \(Z\) to \(Z^{-1}\). Thus \(U^t\ket0=\xi_t\ket0\) for a phase
\(\xi_t\), and applying \(U^t\) to \(\ket k=X^k\ket0\) gives
\[
  U^t\ket k=X^{-k}U^t\ket0=\xi_t\ket{-k}.
\]
After \(D(a,b)\), the output basis index is therefore \(j=a-k\):
the input amplitude \(\psi_{jk}\) is zero unless \(j+k=a\).

The forbidden line is now \(a'=0\), so a losing push would require
\(h_1=a\). But the two input terms contributing to that reading
in~\Cref{eq:odd-direct-readout} have index sums
\[
  j+k=a-2,\qquad (j+2)+(k+2)=a+2.
\]
Neither equals \(a\), since \(p\) is odd. Both amplitudes $\psi_{jk}$ and $\psi_{j+2,k+2}$ are zero.

\medskip
\emph{All remaining turn counts: \(t\notin\{0,(p+1)/2\}\).} Recall that one turn sends \((a,b)\) to \((ra+dsb,sa+rb)\). The rule for \(t\) turns has the same form. Indeed, write \((r+s\theta)^t=r'+s'\theta\). Since \(\theta^2=d\), multiplication by \(r'+s'\theta\) gives
\[
  R^t(a,b)=(r'a+ds'b,\;s'a+r'b).
\]
The determinant of \(R^t\) is one, so \((r')^2-d(s')^2=1\). In particular, \(s'\ne0\): otherwise \(r'=\pm1\) and \(R^t=\pm I\), the two cases already handled.

First compute \(U^t\ket0=\sum_j c_j\ket j\). The operator \(Z\)
has board label \((0,1)\), which \(R^t\) sends to \((ds',r')\).
Since \(Z\ket0=\ket0\), turn covariance~\Cref{eq:cov} gives
\[
  U^t\ket0=U^tZ\ket0=D(ds',r')U^t\ket0.
\]
Now \(D(ds',r')\) sends \(\ket j\) to
\(\eta^{r'(j+ds'/2)}\ket{j+ds'}\). Comparing the coefficient of
\(\ket{j+ds'}\) on both sides gives
\[
  c_{j+ds'}=\eta^{r'(j+ds'/2)}c_j.
\]
Write \(h=ds'\). Starting at \(0\), after \(m\) steps of size \(h\)
we reach \(j=mh\). The recurrence adds \(r'(uh+h/2)\) to the phase
exponent at step \(u\), so the total exponent is
\[
  \sum_{u=0}^{m-1} r'(uh+h/2)
  =\frac{r'hm^2}{2}
  =\frac{r'j^2}{2h}.
\]
Since \(h\ne0\), these steps reach every \(j\in\mathbb F_p\). Thus \(c_j=c_0\,\eta^{r'j^2/(2h)}\). All coefficients have the same magnitude, so normalization gives \(\lvert c_0\rvert=1/\sqrt p\). We will not need its phase.

Next compute \(U^t\ket k\). Since \(\ket k=X^k\ket0\) and the
label \((k,0)\) of \(X^k\) is sent to \((r'k,s'k)\), we have
\[
  U^t\ket k=D(r'k,s'k)U^t\ket0.
\]
To obtain the coefficient of \(\ket j\), take the coefficient of
\(\ket{j-r'k}\) in \(U^t\ket0\) and multiply it by the phase
contributed by \(D(r'k,s'k)\). This gives
\[
\begin{aligned}
  \bra jU^t\ket k
  &=c_0\,\eta^{\,r'(j-r'k)^2/(2ds')+s'k(j-r'k/2)}\\
  &=c_0\,\eta^{[r'(j^2+k^2)-2jk]/(2ds')},
\end{aligned}
\]
where the second equality follows by expanding the square and
using \((r')^2-d(s')^2=1\).

Finally, \(D(a,b)\) sends \(\ket{j-a}\) to
\(\eta^{b(j-a/2)}\ket j\). Thus the amplitude in the actual
endpoint state is
\[
  \psi_{jk}
  =\frac{\eta^{b(j-a/2)}}{\sqrt p}\bra{j-a}U^t\ket k
  =\frac{c_0}{\sqrt p}\,
    \eta^{\,b(j-a/2)
      +[r'((j-a)^2+k^2)-2(j-a)k]/(2ds')}.
\]

The final state~\Cref{eq:odd-direct-readout} uses this amplitude
at \((j,k)\) and at \((j+2,k+2)\), with \(j+k+2=h_1\).
Increasing both indices by \(2\) increases the linear part of the
exponent by \(2b\). In the quadratic part, the sum
\((j-a)^2+k^2\) increases by \(4(j-a+k+2)\), and the product
\((j-a)k\) increases by \(2(j-a+k+2)\). Consequently,
\[
  \psi_{j+2,k+2}
  =\eta^{\,2b+2\frac{r'-1}{ds'}(j-a+k+2)}\psi_{jk}
  =\eta^{\,2b-2\frac{r'-1}{ds'}(a-h_1)}\psi_{jk}.
\]

Now suppose the push \((-h_1,-h_2)\) loses. Its final cell
\((a-h_1,b-h_2)\) is then fixed by \(R^tJ\). Since \(J\) negates
the second coordinate, the first coordinate of this condition is
\[
  r'(a-h_1)-ds'(b-h_2)=a-h_1,
  \qquad\text{so}\qquad
  \frac{r'-1}{ds'}(a-h_1)=b-h_2.
\]
Substituting this into the preceding amplitude formula gives
\(\psi_{j+2,k+2}=\eta^{\,2b-2(b-h_2)}\psi_{jk}
=\eta^{2h_2}\psi_{jk}\). The coefficient of
\(\ket{-h_1,-h_2,s}\) in~\Cref{eq:odd-direct-readout} is
therefore
\[
  \frac{1}{\sqrt{2p}}
  \left(\eta^{-h_2}\eta^{2h_2}\psi_{jk}
        -\eta^{h_2}\psi_{jk}\right)=0.
\]

Thus, in all three cases, every losing push has zero amplitude
for every value \(s\) of the unread third register. Its probability
is therefore zero.

\end{proof}

We now state the quantum upper bound for the odd-prime board. The preceding lemma establishes that the construction returns a winning push sequence. It remains to show that the circuit can be implemented exactly in constant depth over a fixed finite gate set for each odd prime \(p\).

\begin{theorem}[Exact native solver for an odd-prime board]
\label{thm:odd-board-solver}
For every fixed odd prime \(p\), there is a polynomial-time uniform family \((C_n)_{n\geq1}\) of constant-depth circuits over native \(p\)-dimensional Clifford+\(T_p\) together with \(H_{\pm}\) such that each \(C_n\) has size \(O(n)\) and solves \(\mathcal R_p\) with probability one on every input of \(n\) instructions.
\end{theorem}

\begin{proof}
Fix an input \(x=(x_0,\ldots,x_{n-1})\) and any tuple of internal Bell outcomes of positive probability. By Lemma~\ref{lem:join}, the outcome \(P_i\) inserts \(D(P_i)\) after \(U^{x_i}\) and before \(U^{x_{i+1}}\). Moving this displacement through the later turn gates changes its label to \(R^{\,t-s_{i+1}}P_i\) by~\Cref{eq:cov}. Thus, as calculated in~\Cref{eq:z}, the input to the endpoint unitary is, up to a global phase,
\[
  \ket{D(z_*)U^t}_{12}\otimes\ket0_3,
  \qquad
  z_*=\sum_{i=0}^{n-2}R^{\,t-s_{i+1}}P_i .
\]
Here \(z_*\) is the board position immediately before the last push; for \(n=1\), there are no internal measurements and \(z_*=0\).

Apply \(U_{\mathrm{end}}\) from~\Cref{eq:odd-endpoint-unitary} and measure registers \(1,2\) in the computational basis. Their readings are the reported push \(P_{n-1}=-h\), so the final cell is \(z_n=z_*-h\). By Lemma~\ref{lem:povm}, every reading for which \(z_*-h\in\ell_t\) has probability zero. Hence the reported pushes satisfy Definition~\ref{def:search}. This holds conditional on every possible tuple of internal outcomes, and therefore also without conditioning. The conditioning is only for the proof: the internal and endpoint measurements act on disjoint registers, with no adaptation or postselection.

\medskip
\noindent\emph{Exact preparation of the instruction states.}
All registers in the native construction are \(p\)-level systems. We use the native Clifford gates above, including the two-qudit \(\mathrm{SUM}\) gate and their inverses; see \cite{hostens2005stabilizer} for qudit Clifford generators. Our \(T_p\) convention is the cubic phase with diagonal entry \(\eta^{j^3}\) for \(p\geq5\) and \(\exp(2\pi i j^3/9)\) for \(p=3\) \cite{howard2012qudit}. We allow inverse gates.

At each instruction site prepare one candidate \(\ket{U^c}\) for each \(c=0,\ldots,p\). To prepare a candidate, apply \(H_p\) to the first of two zero registers, apply \(\mathrm{SUM}\) from the first to the second to obtain the EPR pair \(\ket{\Phi}\), and apply \(U^c\) to the first register. Note that \(U\) is the explicit Clifford preceding~\Cref{eq:cov}, and \(c\leq p\). Use the bits of \(x_i\), stored in native levels \(0,1\), to swap the selected candidate into the two active ports. In particular, \(x_i=0\) and \(x_i=p\) select different candidates; the instruction is not reduced modulo \(p\). For a basis input, the active pair is exactly \(\ket{U^{x_i}}\) and is in product with the unused pairs.

For completeness, note that selecting the candidate pair is a reversible permutation of a fixed number of computational-basis registers. For \(p=3\), its exact Clifford+\(T_3\) implementation follows from \cite{yeh2022constructing}. For \(p\ge5\), field-affine gates and the qudit Toffoli generate every such permutation with clean ancillas \cite{Aharonov08}. The affine gates are Clifford, and the Toffoli is obtained by Fourier conjugation of the exact Clifford+\(T_p\) implementation of \(\mathrm{CCZ}\) in \cite{heyfron2019quantum}. Thus, the selection is exact and, for fixed \(p\), has constant size and depth without using \(H_{\pm}\).

\medskip
\noindent\emph{Internal Bell measurements.}
For the ordered pair of ports specified in the construction,
subtract the second register from the first and apply \(H_p^\dagger\) to the second. On \(\ket{D(r,c)}\), the subtraction sends each \(\ket{j+r,j}\) to \(\ket{r,j}\), and the inverse Fourier gate sends the remaining Fourier state to \(\ket c\). Thus the two registers contain \((r,c)\), up to an irrelevant phase of the basis vector. In the Bell basis used here \cite{werner2001all}, the vector labelled \(P_i\) is
\(\ket{D(P_i)^\dagger}=\ket{D(-P_i)}\) by~\Cref{eq:weyl}. Negating both coordinates before computational-basis readout therefore reports \(P_i\), exactly the displacement label in Lemma~\ref{lem:join}.

\medskip
\noindent\emph{The three-register endpoint.}
Registers \(1,2\) are the last output port and the first input port,
respectively. Append one clean qudit as register \(3\). First apply \(X^{-1}\) and then \(H_{\pm}\) to register \(3\), where \(H_{\pm}\) is the ordinary Hadamard on the ordered levels \((\ket1,\ket{-1})\) and the identity on the other levels. This is the only use of \(H_{\pm}\). Next apply the basis permutation
\[
  \ket{j,k,\ell}
  \longmapsto
  \ket{\,2\ell-j-k,\ \ell,\ (j-k)/2\,},
\]
and apply \(H_p\), not \(H_p^\dagger\), to register \(2\). The permutation is invertible: from an output \((u,\ell,s)\) one recovers \(j=\ell-u/2+s\) and \(k=\ell-u/2-s\). Being linear over \(\mathbb F_p\), it is implemented exactly by coordinate additions, nonzero scalings, and wire swaps.

To check the implementation against~\Cref{eq:odd-endpoint-unitary}, observe that the permutation followed by \(H_p\) sends each \(\ket{j,k,\ell}\) to precisely \(\ket{B_\ell(j,k)}\), with the positive Fourier exponent prescribed there. On input \(r=0\), the first two gates on register \(3\) prepare \((\ket1-\ket{-1})/\sqrt2\), giving the difference of the two product states in the first line of~\Cref{eq:odd-endpoint-unitary}. On input \(r=2\) they give the corresponding sum; on any other input \(r\) they leave the shifted label \(r-1\). Thus the block implements the stated unitary on its entire basis. Measure registers \(1,2\) and leave register \(3\) unread. Unlike an internal Bell readout, the endpoint readings already equal the reported push: there is no further negation.

\medskip
\noindent\emph{Resources.}
For fixed \(p\), each site preparation, Bell basis change, and endpoint block is a fixed circuit of one- and two-qudit gates. The \(n\) preparations run in parallel, followed by the \(n-1\) internal blocks and the single endpoint block, also in parallel. Hence the depth is \(O(1)\), the size is \(O(n)\), and there is exactly one occurrence of \(H_{\pm}\) per board. The circuit uses one basis copy of the input, ancillas initialized to zero, and only final computational-basis measurements. If binary output digits are required, we label each terminal computational-basis outcome by its $\lceil\log_2 p\rceil$-bit encoding. Given \(1^n\), a deterministic classical algorithm prints the fixed blocks and their wire indices in polynomial time.
\end{proof}

\begin{corollary}[Parallel odd-prime boards]
\label{cor:odd-board-repetition}
For every fixed odd prime \(p\), there is a polynomial-time uniform
family \((C_{n,k})_{n,k\geq1}\) of constant-depth circuits over native
\(p\)-dimensional Clifford+\(T_p\) together with \(H_{\pm}\) such
that each \(C_{n,k}\) has size \(O(kn)\), uses \(H_{\pm}\) once
per board, and solves \(\mathcal R_{p,k}\) with probability one on
every input of \(k\) boards of length \(n\).
\end{corollary}

\begin{proof}
Run \(k\) copies of the circuit of Theorem~\ref{thm:odd-board-solver}
on disjoint registers and return their push sequences in row order.
On every joint input, each row has failure probability zero, so the
probability that any row fails is zero, as required by
Definition~\ref{def:repeated-search}. The copies run in parallel:
the depth remains \(O(1)\), independently of \(k\), while the size
is \(O(kn)\) and the number of occurrences of \(H_{\pm}\) is
exactly \(k\). Listing the copies and their wire indices from
\((1^n,1^k)\) takes polynomial time.
\end{proof}

\section{Beyond the reach of shallow prime-modular circuits}
\label{sec:classical-detailed}

In this section, we bound the average success probability of
\(\mathrm{AC}^0[p]\) circuits for the rotating-board search problems. To do so, we first represent the turn factors exactly by characters and use the Razborov--Smolensky method to approximate the circuit's output bits by low-degree polynomials over \(\mathbb F_p\). We decode the approximated bits into push labels and substitute them into the algebraic predicates of \Cref{sec:predicate}. Obtaining the resulting loss expression \(\mathcal E\) in a single basis: the character basis.

We then turn the count of losing inputs into a rank problem. For a single board, consider the space of \(\mathbb F_{p^2}\)-valued functions that vanish wherever \(\mathcal E=0\) and can take arbitrary values wherever \(\mathcal E\ne0\). This space has one dimension per losing input. Using the structure of the turn frequencies and the
degree bound on the push polynomials, we find many linearly independent vectors in this space. Their number gives a lower bound on the number of losing inputs. For repeated boards, the same argument gives a multiplicative upper bound on joint success, even when the pushes for each board depend on all input rows.

Finally, we account for the approximation error to bound the original circuit's success probability in terms of its size and depth and the number and length of the boards. 

\subsection{The character expansion of the loss}
\label{sec:clb-approximation}

We now express the turn factors and the approximated pushes in the character basis over \(\mathbb F_{p^2}\). We first identify the block structure of the turn frequencies, then show how the degree bound on the push polynomials limits the number of coordinates they can change in each frequency.

\subsubsection*{Rotation frequencies}
For now, we work with one row and suppress its row index. At
instruction \(i\), the push \(P_i\) is applied after the \(x_i\in \mathbb Z/q\mathbb Z\) turns. \footnote{Here we work directly with turn symbols and push labels. Their Boolean encodings are only needed for the circuit analysis, where the \(\mathrm{AC}^0[p]\) solver receives turns and outputs pushes both encoded into bits.} We treat the pushes as fixed field labels until we have identified the turn frequencies.

For \(0\le i\le n\), let \(\alpha^{(i)}:=0^i1^{n-i}\) be the row frequency vector with zeros before position \(i\) and ones from position \(i\) onward. Then \(\chi_{\alpha^{(i)}}(x)\) accounts for the turns from instruction \(i\) to the end of the row, whose total is \(t-s_i\) modulo \(q\) in the notation of \Cref{sec:predicate}. Since \(P_i\) is applied after the turns of instruction \(i\), its turn factor is \(\chi_{\alpha^{(i+1)}}(x)\).

Unwinding the walk, we obtain the final position by rotating \(z_0\)
through all the turns and adding each push rotated only through the
turns that follow it:
\begin{equation}\label{eq:clb-final-position}
 z_n=\chi_{\alpha^{(0)}}(x)z_0
     +\sum_{i=0}^{n-1}\chi_{\alpha^{(i+1)}}(x)P_i .
\end{equation}
Here \(z_0=y_{\mathrm{init}}\) on the binary board and \(z_0=0\) otherwise. In particular, \(\alpha^{(n)}\) is the zero vector: no turns follow the last push, so its coefficient is \(1\).

\paragraph{The binary loss expansion.} By Proposition~\ref{prop:predicate-binary}, we get that for $p=2$ the pushes win exactly when $\chi_{\alpha^{(0)}}(x)z_n+\bigl(\chi_{\alpha^{(0)}}(x)z_n\bigr)^2=1.$ Substitute \Cref{eq:clb-final-position}. Squaring distributes over the sum in characteristic two, so the push terms remain separate. Multiplying characters adds their labels, and squaring a character negates its label because \(2\equiv-1\pmod 3\). Hence
\begin{equation}\label{eq:clb-binary-expanded}
\begin{aligned}
  \mathcal E
  ={}&1
  -\bigl[\chi_{-\alpha^{(0)}}(x)\bigr]\,y_{\mathrm{init}}
  -\bigl[\chi_{\alpha^{(0)}}(x)\bigr]\,y_{\mathrm{init}}^2\\
  &-\sum_{i=0}^{n-1}\left(
      \bigl[\chi_{\alpha^{(0)}+\alpha^{(i+1)}}(x)\bigr]\,P_i
      +\bigl[\chi_{-(\alpha^{(0)}+\alpha^{(i+1)})}(x)\bigr]\,P_i^2
    \right).
\end{aligned}
\end{equation}
The labels of the bracketed characters are the \emph{turn frequencies}. 

\paragraph{The odd-prime loss expansion.} For odd \(p\), by Proposition~\ref{prop:predicate}, the pushes lose exactly when \(z_n=R^tJ(z_n)\). In field notation,
\[
  \chi_{\alpha^{(0)}}(x)
  \bigl(z_n-\chi_{\alpha^{(0)}}(x)z_n^p\bigr)^{p-1}
  =
  \begin{cases}
    0, & \text{if the pushes lose},\\
    -1, & \text{if the pushes win}.
  \end{cases}
\]
Thus the loss indicator is
\begin{equation}\label{eq:clb-odd-loss}
  \mathcal E (x)
  =1+\chi_{\alpha^{(0)}}(x)
       \bigl(z_n-\chi_{\alpha^{(0)}}(x)z_n^p\bigr)^{p-1},
\end{equation}
which is \(0\) when the pushes reach a valid position and \(1\) otherwise.

In the binomial expansion of \(\bigl(z_n-\chi_{\alpha^{(0)}}(x)z_n^p\bigr)^{p-1}\),
choosing \(z_n\) from \(\ell\) factors and \(-\chi_{\alpha^{(0)}}(x)z_n^p\) from the other \(p-1-\ell\) gives
\[
  \chi_{\alpha^{(0)}}(x)
  \bigl(z_n-\chi_{\alpha^{(0)}}(x)z_n^p\bigr)^{p-1}
  =
  \sum_{\ell=0}^{p-1}
    \binom{p-1}{\ell}(-1)^{p-1-\ell}
    \bigl[\chi_{(p-\ell)\alpha^{(0)}}(x)\bigr]\,
    z_n^\ell(z_n^p)^{p-1-\ell}.
\]
The label \((p-\ell)\alpha^{(0)}\) comes from the \(p-1-\ell\) copies of \(\chi_{\alpha^{(0)}}(x)\) chosen inside the power and the one copy outside it. At this stage, the powers still apply to the entire expressions \(z_n\) and \(z_n^p\).

Now substitute \Cref{eq:clb-final-position}, with \(z_0=0\). Taking the \(p\)th power distributes over the sum, and
\(\chi_\alpha(x)^p=\chi_{-\alpha}(x)\). Hence
\[
  z_n^\ell(z_n^p)^{p-1-\ell}
  =
  \left(
    \sum_{i=0}^{n-1}
      \bigl[\chi_{\alpha^{(i+1)}}(x)\bigr]\,P_i
  \right)^\ell
  \left(
    \sum_{i=0}^{n-1}
      \bigl[\chi_{-\alpha^{(i+1)}}(x)\bigr]\,P_i^p
  \right)^{p-1-\ell}.
\]
Expanding these powers means choosing one summand from each copy of each sum. Let \(I_+\) be the list of \(\ell\) indices chosen from the first sum and \(I_-\) the list of \(p-1-\ell\) indices chosen from the second. An index \(i\) may occur more than once: different copies of a sum can supply the same push.

Each choice \(i\in I_+\) contributes \(P_i\) and adds the suffix
label \(\alpha^{(i+1)}\). Each choice \(i\in I_-\) contributes
\(P_i^p\) and subtracts that suffix label. Multiplying these
characters with the bracketed character from the binomial expansion
therefore gives, up to a scalar in \(\mathbb F_p\), the term
\[
  \bigl[\chi_\beta(x)\bigr]\,
  \left(\prod_{i\in I_+}P_i\right)
  \left(\prod_{i\in I_-}P_i^p\right),
  \qquad
  \beta=(p-\ell)\alpha^{(0)}
      +\sum_{i\in I_+}\alpha^{(i+1)}
      -\sum_{i\in I_-}\alpha^{(i+1)}.
\]
The sums and products count repeated indices with their
multiplicities. Thus the bracketed character records the full
rotation frequency of the term, while the remaining product
contains exactly \(p-1\) push labels or their conjugates.

We now define blocks partition to analyze frequencies. 
\begin{definition}[The block partition.]
Assume \(n\ge p\). For each row \(j\), partition its positions into the \(p\) blocks
\[
  B_{j,b}
  =\left\{(j,a):
      \left\lfloor\frac{(b-1)n}{p}\right\rfloor
      \le a<
      \left\lfloor\frac{bn}{p}\right\rfloor
    \right\},
  \qquad b=1,\ldots,p.
\]
\end{definition}
These blocks are consecutive and their lengths differ by at most one. A frequency \(\beta\) is \emph{constant and nonzero on a whole block} \(B_{j,b}\) if there is a single \(c\in(\mathbb Z/q\mathbb Z)\setminus\{0\}\) such that \(\beta_{j,a}=c\) for every \((j,a)\in B_{j,b}\).  

We now show that every rotation frequency in the loss expansion is constant and nonzero on at least one whole block of its row.

\begin{lemma}[Whole-block rotation frequencies]
\label{lem:clb-block-frequencies}
For each row \(j\), its loss indicator admits an expansion
\begin{equation}\label{eq:clb-formal-loss}
  \mathcal E_j(x,y)
  =1+\sum_\beta \bigl[\chi_\beta(x)\bigr]\,\tau_\beta(y),
\end{equation}
where the sum ranges over frequencies \(\beta\) that are zero outside row \(j\) and constant and nonzero on at least one whole block of that row. For each \(\beta\), the coefficient \(\tau_\beta(y)\) is an \(\mathbb F_p\)-linear combination of products of at most \(p-1\) push labels or their conjugates under \(P\mapsto P^p\).
\end{lemma}

\begin{proof}
Grouping the terms above by their rotation frequency \(\beta\) gives \Cref{eq:clb-formal-loss}. Each product in \(\tau_\beta(y)\) contains at most \(p-1\) push labels or their conjugates. Since the rotation characters involve only turns in row \(j\), we extend their frequency labels by zeros outside that row. It remains to verify the whole-block property.

On the binary board, \Cref{eq:clb-binary-expanded} shows that each rotation frequency takes only the values \(1\) and \(2\) within the row and changes value at most once. This can split at most one of the two blocks, leaving at least one block constant and nonzero.

For an odd-prime board, the suffix terms in \(\beta\) can lower the starting value \(p-\ell\) by at most \(p-1-\ell\) or raise it by at most \(\ell\). Thus every entry in the row lies between \(1\) and \(p\), and is nonzero modulo \(p+1\).

Each of the \(p-1\) suffix terms can introduce at most one change between consecutive entries. A change can split at most one block, so these changes cannot split all \(p\) blocks. On any block with no change in its interior, \(\beta\) is constant and nonzero.
\end{proof}

\subsubsection*{Approximating and decoding the pushes}\label{subsec:polyApprox}
We now bring in the $\AC^0[p]$ circuits. We use the gate-by-gate Razborov--Smolensky approximation to represent all output bits of the solver, including bits that share intermediate gates.

\begin{lemma}[\cite{smolensky1987algebraic}]
\label{lem:clb-approximation}
Let a Boolean circuit over $\AND$, $\OR$, $\NOT$, and zero-residue \(\mathrm{MOD}_p\) have size \(S\) and depth at most \(d\). For every integer \(r\ge1\), there is a random family of output polynomials over \(\mathbb F_p\), of degree at most
\[
 \Delta=\max\{1,(p-1)r\}^{d},
\]
such that, for every fixed Boolean input, all outputs agree with the circuit simultaneously with probability at least \(1-Sp^{-r}\). Every polynomial outputs values in $\mathbb F_2$.
\end{lemma}

The previous lemma chooses one polynomial for each gate and use it wherever the gate's output is needed. When evaluated on the bits that the gate receives in the original circuit, each polynomial gives the wrong answer with probability at most \(p^{-r}\). By the union bound, the probability that any of these tests fails is at most \(Sp^{-r}\). If every test passes, the polynomial evaluation agrees with the original circuit gate by gate, so all outputs are correct.

Each gate polynomial maps bits to bits and has degree at most \(\max\{1,(p-1)r\}\). Composing these polynomials through at most \(d\) layers gives the degree bound \(\Delta\). 

Now fix a draw of the polynomials and decode their outputs. Each block of \(w_p=2\lceil\log_2 p\rceil\) output bits encodes a push in \(\mathbb F_p^2\). Let \(L(a)\) be the field label in \(\mathbb F_p^2\) of the push encoded by \(a\), with \(L(a)=0\) for unused codes. For a block \(b\), the decoded push is
\[
  P(a)=\sum_{b\in\{0,1\}^{w_p}}
       L(b)\prod_{i=1}^{w_p}
       \bigl(a_i b_i+(1-a_i)(1-b_i)\bigr).
\]
The product is \(1\) when \(a=b\) and \(0\) otherwise, so the sum returns exactly \(L(a)\).

Each factor in the product is linear in \(b_i\). The bit polynomials are defined over \(\mathbb F_p\). Since \(\mathbb F_p\) is a subfield of \(\mathbb F_{p^2}\), evaluating them in  \(\mathbb F_{p^2}\) gives the same sums, products, and output bits. Thus, substituting the degree-\(\Delta\) approximation for each bit gives a polynomial over \(\mathbb F_p\) of degree at most \(w_p\Delta\) for each component of $(a+b\theta) \in \mathbb F_{p^2}$. For a conjugate push, replace \(L(a)\) by \(L(a)^p\); the bit tests and degree bound stay the same.

The push expression \(\tau_\beta(y)\) in \Cref{eq:clb-formal-loss} is a sum of products of at most \(p-1\) push labels or their conjugates. After substitution, its degree is therefore at most
\begin{equation}\label{eq:clb-degree}
  D=(p-1)w_p\Delta
   =(p-1)w_p\max\{1,(p-1)r\}^{d}.
\end{equation}

\paragraph{Sparse frequency shifts.}
We now convert the degree bound into a bound on how many coordinates a push term can change in a rotation frequency. For that we need to put the push polynomials in the same representation as the turn factors, we expand them in the character basis. The circuit's output-bit polynomials are over \(\mathbb F_p\), and decoding the pushes gives polynomials over \(\mathbb F_{p^2}\). These polynomials still take bits as inputs, whereas the characters take turn symbols in \(G=(\mathbb Z/q\mathbb Z)^{n}\).

Let \(\mathsf{enc}(x):(\mathbb Z/q\mathbb Z) \mapsto \{0,1\}^{\log_2(q)}\) be the canonical bit encoding of \(x\in G\), obtained by encoding each turn symbol separately in \(\lceil\log_2 q\rceil\) bits and concatenating the blocks. By \Cref{eq:clb-orthogonality}, we can write its character expansion directly on legal bit strings:
\[
  f(z)=\sum_{\nu\in G}\widehat f(\nu)
       \chi_\nu\bigl(\mathsf{enc}^{-1}(z)\bigr),
  \qquad
  \widehat g(\nu)=\frac{1}{|G|}
       \sum_{x \in G}
       f(\mathsf{enc}(x))\chi_{-\nu}\bigl(x\bigr).
\]
The coefficients and sums are in \(\mathbb F_{p^2}\), where \(|G|=q^{n}\).

\begin{lemma}[Frequency support of a polynomial]
\label{lem:clb-small-support}
Let \(f\) be a polynomial over \(\mathbb F_{p^2}\) of degree at most \(D\) in the circuit's input bits, and set \(g(x)=f(\mathsf{enc}(x))\). Then \(\widehat g(\nu)=0\) whenever \(\operatorname{wt}(\nu)>D\).
\end{lemma}

\begin{proof}
The coefficient formula is linear in \(f\), so we can compute the contribution of each monomial separately and add the results. Indeed, writing \(f=\sum_i c_i m_i\), we have
\[
\begin{aligned}
  \widehat g(\nu)
  &=\frac{1}{|G|}\sum_{x\in\mathcal X}
    \left(\sum_i c_i m_i(x)\right)
    \chi_{-\nu}\bigl(\mathsf{enc}(x)\bigr)\\
  &=\frac{1}{|G|} \sum_i c_i
    \left(\sum_{x\in\mathcal X}
    m_i(x)\chi_{-\nu}\bigl(\mathsf{enc}(x)\bigr)\right).
\end{aligned}
\]
The parenthesized sum is the coefficient of the monomial \(m\) at frequency \(\nu\). A monomial of degree at most \(D\) uses at most \(D\) bits. Because each bit belongs to the encoding of just one turn symbol, the monomial reads bits from at most \(D\) symbol blocks.

If \(\operatorname{wt}(\nu)>D\), some position \(u\) has \(\nu_u\ne0\) even though the monomial reads no bit from block \(u\). In the coefficient sum, fix all other blocks and vary block \(u\) over its legal codes. The monomial does not change, while the decoded symbol at \(u\) runs through all \(q\) residues. The inner sum therefore contains the factor
\[
  \sum_{a=0}^{q-1}\zeta^{-\nu_u a}=0.
\]
Thus every monomial contributes zero at frequency \(\nu\), and so does their sum.
\end{proof}

Let \(\mathcal E(x)\) be the loss expression obtained by substituting the decoded polynomial pushes into \Cref{eq:clb-formal-loss} and evaluating them on \(\mathsf{enc}(x)\) for a specific row. By \Cref{eq:clb-degree}, the polynomial obtained from each \(\tau_\beta(y)\) has degree at most \(D\). The lemma therefore writes its restriction to \(G\) as a sum of characters \(\chi_\nu\) with \(\operatorname{wt}(\nu)\le D\). Multiplying by the corresponding turn factor adds the frequency labels:
\[
  \chi_\beta(x)\chi_\nu(x)=\chi_{\beta+\nu}(x).
\]
Consequently,
\begin{equation}\label{eq:clb-sparse}
  \mathcal E(x)=1+
  \sum_{\substack{\beta,\nu\\\operatorname{wt}(\nu)\le D}}
       c_{\beta,\nu}\chi_{\beta+\nu}(x),
  \qquad c_{\beta,\nu}\in \mathbb F_{p^2}.
\end{equation}
Each turn frequency \(\beta\) is constant and nonzero on at least one whole block of that row. The push frequency \(\nu\) may be nonzero in any row, but it changes at most \(D\) coordinates of \(\beta\) in total. This is a restriction on each term, not a degree bound on \(\mathcal E\) itself.

\subsection{A rank bound on joint success}
\label{sec:clb-rank}
We now bound the fraction of inputs on which all $k$ loss functions vanish. 

For a fixed draw of the approximating polynomials, let \(Z\) be the set of turn inputs for which the decoded pushes win on all \(k\) boards. Writing \(G=(\mathbb Z/q\mathbb Z)^{kn}\) for the input space, with \(k\) rows of \(n\) turn symbols, we define
\begin{equation}\label{eq:clb-common-zero}
  Z=\{x\in G:\mathcal E_1(x)=\cdots =\mathcal E_k(x)=0\}.
\end{equation}

If the original circuit succeeds and the approximating polynomials agree with all its output bits, then \(x\in Z\). Thus a circuit success outside \(Z\) requires an approximation error. Averaging over the input and the polynomial draw gives
\[
  \Pr[\text{original circuit succeeds}]
  \le \Pr[x\in Z]+Sp^{-r}.
\]
It therefore suffices to bound \(|Z|/|G|\) for every polynomial draw, even if decoding some illegal outputs causes \(Z\) to overcount wins.

\subsubsection*{Counting losing inputs by rank}\label{subsubsec:counting}

Consider a single board with input space $G=(\mathbb Z/q\mathbb Z)^n$ and zero set $Z$. The space of $\mathbb F_{p^2}$-valued truth tables that vanish on $Z$ has one free entry for each input outside $Z$. It therefore has dimension $|G|-|Z|$ and contains $|F|^{|G|-|Z|}$ truth tables.

By \Cref{eq:clb-orthogonality}, the characters form a basis for all $\mathbb F_{p^2}$-valued functions on $G$. Take any truth table $v$ that vanishes on $Z$ and write $v=\sum_{\gamma\in G}c_\gamma\chi_\gamma$. Since $\mathcal E$ is one outside $Z$, multiplication by $\mathcal E$ leaves
$v$ unchanged. Hence
\[
v=v\mathcal E
=\sum_{\gamma\in G}c_\gamma
\bigl(\chi_\gamma\mathcal E\bigr).
\]
Thus the products $\chi_\gamma\mathcal E$ span the subspace. Multiplication by $\mathcal E$ erases differences on $Z$, so different multipliers can yield the same truth table. What matters is the size of a largest independent collection of products, which is exactly $|G|-|Z|$.

It therefore suffices to exhibit many independent products: their number lower-bounds the number of losing inputs. To find them, we introduce a score that uses the whole-block structure of the turn frequencies and the sparse changes allowed by the degree bound on the push polynomials.

\paragraph{Scoring frequencies by block margins.}
We now return to \(k\) boards. To find independent products \(\chi_\alpha\mathcal E_j\), we will compare the score of \(\alpha\) with the scores of the shifted labels \(\alpha+\beta+\nu\). The score tracks zero's lead in each block: a constant nonzero shift can wipe out that lead, while a sparse shift can change only a few entries.

For a block \(B\) and a frequency label \(\alpha\), let
\[
  C_{B,a}(\alpha)=|\{u\in B:\alpha_u=a\}|,\qquad
  g_B(\alpha)=C_{B,0}(\alpha)-\max_{a\ne0}C_{B,a}(\alpha).
\]
Thus \(g_B(\alpha)\) is positive exactly when zero occurs more often than any other residue in \(B\). Zero need not occupy a majority of the block; it only needs to occur more often than the next most frequent residue.

For row \(j\), take the smallest block margin, truncated at zero, and sum these row scores:
\begin{equation}\label{eq:clb-score}
  m_j(\alpha)=\max\{0,\min_{B\text{ in row }j}g_B(\alpha)\},
  \qquad
  \Phi(\alpha)=\sum_{j=1}^k m_j(\alpha).
\end{equation}
A row contributes nothing if zero fails to lead in even one block. Otherwise it contributes the margin in its weakest block. The scores are ordinary integers, not field elements.

\medskip
\noindent \textit{Effect of sparse frequency changes}. Changing one coordinate affects only one block. Each count in that block changes by at most one, so each difference \(C_{B,0}-C_{B,a}\) changes by at most two. Taking the minimum of these differences, then the minimum across blocks and the positive part, preserves this bound. Only one row score changes, so the total score also changes by at most two. Applying this one coordinate at a time gives
\begin{equation}\label{eq:clb-lipschitz}
  |\Phi(\alpha')-\Phi(\alpha)|
  \le 2\,|\{u:\alpha'_u\ne\alpha_u\}|.
\end{equation}

In particular, a push frequency \(\nu\) of weight at most \(D\) can recover at most \(2D\) points in total, even if it touches several rows. Thus if a turn shift \(\beta\) lowers the score by more than \(2D\), the combined shift \(\beta+\nu\) still leaves the score strictly below that of \(\alpha\).

The next lemma uses this strict inequality to select linearly independent products.

\begin{lemma}[Multiplicative rank bound]
\label{lem:clb-rank}
Suppose \(E_1,\ldots,E_k\) are of the form~\Cref{eq:clb-sparse} with the fixed \(p\)-block partition. Let
\[
 \rho_{p,n,D}
 =\Pr_{\alpha^{(j)}\text{ uniform}}
       [m_j(\alpha)>2D],
\]
where a single frequency row is sampled uniformly from
\((\mathbb Z/q\mathbb Z)^n\).
Then their common zero set satisfies
\begin{equation}\label{eq:clb-rank}
 \frac{|Z|}{|G|}\le(1-\rho_{p,n,D})^k.
\end{equation}
\end{lemma}
\begin{proof}
Select the labels
\[
 \mathcal A=\{\alpha\in G:m_j(\alpha)>2D\text{ for at least one row }j\}.
\]
For each \(\alpha\in\mathcal A\), choose one such row, denoted \(j(\alpha)\), and form the function
\begin{equation}\label{eq:extended_error_poly}
 F_\alpha=\chi_\alpha E_{j(\alpha)}= \chi_\alpha+\sum_{\substack{\beta,\nu\\\operatorname{wt}(\nu)\le D}} c_{\beta,\nu}\chi_{\beta+\nu+\alpha}.
\end{equation}
It is zero on \(Z\). Its expansion has the distinguished term \(\chi_\alpha\), with coefficient one, and other candidate frequencies \(\alpha+\beta+\nu\).

\smallskip
\noindent\emph{Every other frequency has strictly smaller score.}
Fix such a candidate $\alpha \in A$ and put \(j=j(\alpha)\). On some block \(B\) of row \(j\), \(\beta\) is the constant \(c\ne0\) by Lemma~\ref{lem:clb-block-frequencies}. Thus, 
\[
 C_{B,0}(\alpha+\beta)-C_{B,c}(\alpha+\beta)
 =C_{B,-c}(\alpha)-C_{B,0}(\alpha)
 \le-g_B(\alpha)< 0.
\]
Consequently \(m_j(\alpha+\beta)=0\), regardless of what happens in the other blocks of row \(j\). All other row scores are unchanged because \(\beta\) is zero outside row \(j\). It follows that
\[
 \Phi(\alpha+\beta)=\Phi(\alpha)-m_j(\alpha).
\]
Now apply~\Cref{eq:clb-lipschitz} to the sparse perturbation:
\begin{equation}\label{eq:clb-triangular}
 \Phi(\alpha+\beta+\nu)
 \le\Phi(\alpha)-m_j(\alpha)+2D
 <\Phi(\alpha).
\end{equation}
This is valid even if other rows have ties or tiny margins. It is also valid for every candidate term, however many terms appear in~\Cref{eq:extended_error_poly}.

\smallskip
\noindent\emph{The functions are linearly independent.}
For sake of contradiction suppose
\[
  \sum_{\alpha\in\mathcal A}a_\alpha F_\alpha=0
\]
with at least one \(a_\alpha\ne0\). Choose \(\alpha_*\) with \(a_{\alpha_*}\ne0\) for which \(\Phi(\alpha_*)\) is largest. We examine the coefficient of \(\chi_{\alpha_*}\) in this sum.

For every \(\alpha\) with \(a_\alpha\ne0\), each shifted frequency in \(F_\alpha\) satisfies
\[
  \Phi(\alpha+\beta+\nu)<\Phi(\alpha)\le \Phi(\alpha_*),
\]
where the strict inequality is \Cref{eq:clb-triangular}. Thus no shifted term in any of these functions can have frequency \(\alpha_*\). Among the distinguished terms \(\chi_\alpha\), only the one in \(F_{\alpha_*}\) has that
frequency, even if several labels tie for the largest score.

The coefficient of \(\chi_{\alpha_*}\) is therefore \(a_{\alpha_*}\ne0\). This contradicts the assumed zero sum, because the characters form a basis. The same argument applies to any linear combination with at least one nonzero coefficient,so the functions \(F_\alpha\), \(\alpha\in\mathcal A\), are
linearly independent.

\smallskip
\noindent \emph{Independence forces many failures.}
Every \(F_\alpha\) vanishes on \(Z\), so these independent
functions lie in a space of dimension \(|G|-|Z|\).
Thus \(|\mathcal A|\le|G|-|Z|\).
Under a uniform choice of \(\alpha\in G\), its rows are
independent. The probability that no row has margin greater
than \(2D\) in every block is \((1-\rho_{p,n,D})^k\).
Therefore
\[
 \frac{|\mathcal A|}{|G|}
 =1-(1-\rho_{p,n,D})^k,
\]
which gives~\Cref{eq:clb-rank}.
Only the independently sampled \emph{frequency rows} are used
in this count. The circuit's outputs need not be independent.
\end{proof} 

\noindent The multiplicative bound uses only the independence of the sampled frequency rows. The approximate pushes on each board may depend on the inputs to all \(k\) boards.

\paragraph{Counting the useful frequency rows.}
We now estimate the fraction \(\rho_{p,n,D}\) of the \(q^n\) frequency rows in which zero leads by more than \(2D\) in every block. We show that \(\rho_{p,n,D}=q^{-p}-o(1)\) when \(D=o(\sqrt n)\).

\begin{lemma}[Counting frequency rows with large block margins]
\label{lem:clb-count}
For each prime \(p\), there is a constant \(A_p>0\) such that for
all \(n\ge 2p\) and \(D\ge 0\),
\begin{equation}\label{eq:clb-rho}
  \rho_{p,n,D}\geq \max\left \{ 0, q^{-p}- A_p\frac{D+1}{\sqrt n}\right \} .
\end{equation}
\end{lemma}
The proof is given in Appendix~\ref{app:clb-count}.

\smallskip
For a single binary board, there are two blocks and three colors. Lemma~\ref{lem:clb-count} and \ref{lem:clb-rank} imply that the decoded polynomial approximation loses on at least a \(1/9-o(1)\) fraction of single-board inputs. For \(k\) binary boards, the margin-score argument yields \((1-\rho_{2,n,D})^k\) as an upper bound on joint success,
even when every push depends on all rows.

\subsection{The classical soundness theorem}
\label{sec:clb-soundness}

We now combine the rank and counting lemmas from \Cref{sec:clb-rank} to bound the probability that the pushes decoded from the polynomial approximation in \Cref{sec:clb-approximation} win on all boards. Accounting for disagreements between the approximate and actual output bits then gives the bound for the original circuit.

\begin{theorem}[Classical soundness for repeated boards]
\label{thm:clb-quantitative}
Fix a prime \(p\) and a depth bound \(d\ge 1\). For all sufficiently large \(n\) and every \(k\ge 1\), any randomized \(\mathrm{AC}^0[p]\) circuit of depth at most \(d\) and size \(\exp(O(n^{1/(2d)}))\), with a sufficiently small implicit constant in the size exponent, has success probability at most
\[
  \exp(-\Omega(k))+\exp(-\Omega(n^{1/(2d)}))
\]
on \(\mathcal R_{p,k}\) with \(n\) independent uniform turns per board.
\end{theorem}

\begin{proof}
Fix the circuit's random coins, and write \(S\) for its size. For an integer \(r\ge 1\), draw the approximating polynomials from Lemma~\ref{lem:clb-approximation}. For each draw, the decoded loss functions have the form \Cref{eq:clb-sparse}, with degree bound \(D\) given by \Cref{eq:clb-degree}. Combining Lemma~\ref{lem:clb-rank} and \ref{lem:clb-count} therefore bounds the average success of the approximation by
\[
  \left(1-q^{-p}+A_p\frac{D+1}{\sqrt n}\right)^k,
\]
where \(q=p+1\). This bound holds for every draw.

If the circuit succeeds and the approximation agrees with all its output bits, then the approximate answer is also valid. The probability of any disagreement is at most \(Sp^{-r}\) on each input. Averaging over the inputs and the polynomial draw, and then over the circuit's coins, gives
\begin{equation}\label{eq:clb-final-bound}
  \Pr[\text{all boards win}]
  \le
  \left(1-q^{-p}+A_p\frac{D+1}{\sqrt n}\right)^k+Sp^{-r}.
\end{equation}
In particular, whenever \(A_p(D+1)/\sqrt n\le q^{-p}/2\), the inequality \(1-u\le e^{-u}\) gives
\begin{equation}\label{eq:clb-exponential-rows}
  \Pr[\text{all boards win}] \le \exp\!\left(-\frac{k}{2q^p}\right)+Sp^{-r}.
\end{equation}

Suppose \(S\le\exp(\gamma   n^{1/(2d)})\), where \(\gamma >0\) depends only on
\(p,d\) and will be chosen below. Take
\[
  r=\left\lceil\frac{2\gamma n^{1/(2d)}}{\log p}\right\rceil.
\]
Then \(Sp^{-r}\le\exp(-\gamma n^{1/(2d)})\). By \Cref{eq:clb-degree}, \(D=O(r^d)\), so $(D+1)/(\sqrt n)=O\left(\gamma^d+n^{-1/2}\right)$. Choosing \(\gamma\) sufficiently small and then \(n\) sufficiently large ensures \(A_p(D+1)/\sqrt n\le q^{-p}/2\). Substituting into \Cref{eq:clb-exponential-rows} gives
\[
  \Pr[\text{all boards win}]\le \exp\!\left(-\frac{k}{2q^p}\right)  +\exp\!\left(-\gamma n^{1/(2d)}\right),
\]
as claimed.
\end{proof}

For a fixed number of boards, polynomial-size circuits admit a
sharper constant in the success bound.

\begin{corollary}[A fixed number of boards]
\label{cor:clb-fixed}
Fix \(p,k,d\) and \(c>0\). Every randomized \(\mathrm{AC}^0[p]\)
circuit of depth at most \(d\) and size at most \(N^c\), where
\(N=kn\lceil\log_2(p+1)\rceil\) is the encoded input length, has average success
probability on \(\mathcal R_{p,k}\) at most
\[
  \bigl(1-(p+1)^{-p}\bigr)^k+o(1)
\]
under independent uniform turn symbols.
\end{corollary}

\begin{proof}
Choose
\[
  r=\left\lceil\log_p\bigl((S+1)(n+1)^2\bigr)\right\rceil.
\]
Then \(Sp^{-r}\le(n+1)^{-2}\). Since \(S\le N^c\) and \(p,k,d,c\) are fixed, \Cref{eq:clb-degree} gives
\(D=O((1+\log n)^d)=o(\sqrt n)\), uniformly over the circuits. Substituting into \Cref{eq:clb-final-bound} gives 
the stated average bound.
\end{proof}

For \(p=2\), four boards suffice to make this bound strictly less than \(2/3\) for all sufficiently large \(n\). For odd \(p\), \((p+1)^p\) boards suffice. In either case, every such circuit has an input on which its success probability is less than \(2/3\).

\section{Separating shallow quantum from modular circuits}\label{sec:theorem}

Finally, for a suitable choice of parameters for our rotating-board search problems defined in \Cref{sec:boards}, we combine the exact quantum solvers from \Cref{sec:quantum} with the lower bounds for \(\mathrm{AC}^0[p]\) circuits established in \Cref{sec:classical-detailed}. 

\paragraph{Board parameters.}
Fix a prime \(p\) and let \(n\ge 1\) be the number of turn symbols per board. In \(\mathcal R_{p,k}\), take \(k=n\) boards, giving a Boolean input length of \(N=kn\lceil\log_2(p+1)\rceil\).

\begin{theorem}
\label{thm:clb-strong-separation}
The uniform Boolean-encoded rotating-board search problem \(\mathcal R_{p,k}\) can be solved with probability one on every \(N\)-bit input by a polynomial-time uniform family of constant-depth, linear-size quantum circuits. The solver uses qubit Clifford+\(T\) for \(p=2\) and native \(p\)-dimensional Clifford+\(T_p\) together with \(H_{\pm}\) for odd \(p\). In contrast, for every fixed depth $d\ge 1$, there exists a constant $c>0$ such that, for all sufficiently large $n$, any randomized $\mathrm{AC}^0[p]$ circuit of depth at most $d$ and size at most $\exp(cN^{1/(4d)})$ succeeds with probability at most $\exp(-\Omega(N^{1/(4d)}))$ when the turn symbols are drawn independently and uniformly.
\end{theorem}

\begin{proof}
For the quantum solutions apply Corollary~\ref{cor:binary-board-repetition} and \ref{cor:odd-board-repetition} to the \(k\) boards. The local turn selector treats any unused input code as a zero-turn instruction.

For odd $p$, we measure the output qudits in the computational basis and then encode each outcome separately in $\lceil\log_2 p\rceil$ bits. This is a fixed local classical relabeling. For $p=2$, the measurement outcomes are already bits.

All rows run in parallel and each is solved with probability one. The depth remains \(O(1)\) and the size is \(O(k(n+1))=O(N)\). Given \(1^N\) at one of these lengths, a deterministic classical algorithm recovers \(n\) and lists the fixed gate blocks and their wire indices in polynomial time.

\smallskip
\noindent\emph{Classical lower bound.}
The encoded input length gives
\[
  n^{1/(2d)}=\Theta(N^{1/(4d)}).
\]
A size bound of \(\exp(O(N^{1/(4d)}))\) with a sufficiently small constant in the exponent meets the hypothesis of \Cref{thm:clb-quantitative}, which gives
\[
\Pr[\text{all boards win}]\le \exp(-\Omega(n))+\exp(-\Omega(n^{1/(2d)})).
\]
Since \(d\ge 1\) and \(n=\Theta_p(\sqrt N)\), the sum is at most \(\exp(-\Omega_{p,d}(N^{1/(4d)}))\) for sufficiently large \(n\).
\end{proof}

The separation uses a different rotating-board problem for each prime \(p\), but the size and success bounds have the same asymptotic form across primes, with constants that may depend on \(p\). By Corollary~\ref{cor:clb-fixed}, a sufficiently large constant number of boards already forces polynomial-size \(\mathrm{AC}^0[p]\) circuits to fail with probability greater than \(2/3\) on average for sufficiently large \(n\). The exponent \(1/(4d)\) comes from the choice \(k=n\) and is not claimed to be optimal. The classical lower bound is specific to \(\mathrm{AC}^0[p]\); it does not cover mixed-modulus.

\printbibliography

\appendix

\section{Counting frequency rows with large margins}
\label{app:clb-count}

\begin{proof}[Proof of Lemma~\ref{lem:clb-count}]
Recall that \(\rho_{p,n,D}\) is the probability that zero leads by more than \(2D\) in every block of a uniformly sampled frequency row. We first estimate this probability for one block and then multiply over the \(p\) independent blocks.

Take a block \(B\) of length \(m\), and let \(\varepsilon_m\) be the probability that its two largest counts differ by at most \(2D\). Outside this event, exactly one residue leads every other residue by more than \(2D\). Renaming the residues preserves the distribution of the block, so each of the \(q\) residues accounts for the same share of these outcomes. In particular,
\[
  \Pr[g_B(\alpha)>2D]=\frac{1-\varepsilon_m}{q}.
\]
It remains to bound \(\varepsilon_m\). If the two largest counts are within \(2D\) of each other, then some pair of distinct residues has counts that close. We therefore estimate the probability for one fixed pair and then take a union bound over all pairs.

\smallskip
\noindent\emph{Bounding the probability of a near tie.}
Fix two distinct residues \(a,b\), and let \(T=C_{B,a}+C_{B,b}\) count the entries that are either \(a\) or \(b\). Conditioning on \(T\) reduces the comparison of the two counts to a fair binomial count. We first bound the probability that there are too few such entries, namely \(T<m/q\).

Each entry belongs to \(\{a,b\}\) with probability \(2/q\), independently of the other entries. Thus \(T\sim\operatorname{Bin}(m,2/q)\), with
\[
  \mathbb E[T]=\frac{2m}{q},
  \qquad
  \operatorname{Var}(T)
    =\frac{2m}{q}\left(1-\frac{2}{q}\right)
    \le\frac{2m}{q}.
\]
Since \(T<m/q\) puts \(T\) at least \(m/q\) away from its mean, Chebyshev's inequality gives
\[
  \Pr[T<m/q]
  \le\frac{\operatorname{Var}(T)}{(m/q)^2}
  \le\frac{2q}{m}.
\]

Now condition on \(T=t\). Given the positions of the \(t\) entries in \(\{a,b\}\), their residues are independent fair choices between \(a\) and \(b\). The distribution of the count \(W\) of \(a\)'s is therefore \(\operatorname{Bin}(t,1/2)\), regardless of which positions were selected. The count of \(b\)'s is \(t-W\), so
\[
  |C_{B,a}-C_{B,b}|\le 2D\quad\Longleftrightarrow\quad |2W-t|\le 2D.
\]
This restricts \(W\) to the interval \([t/2-D,t/2+D]\), which contains at most \(2D+1\) integers.

The most likely exact count is a count closest to \(t/2\). By Stirling's formula, for an absolute constant \(\gamma\),
\[
  \max_u\Pr[W=u\mid T=t]=2^{-t}\binom{t}{\lfloor t/2\rfloor} \le\frac{\gamma}{\sqrt{t+1}}.
\]
Thus, whenever \(t\ge m/q\), the at most \(2D+1\) counts that give a near tie have total conditional probability at most \(C(2D+1)\sqrt{q/m}\). Adding the probability of \(T<m/q\) gives
\[
  \Pr[|C_{B,a}-C_{B,b}|\le 2D]\le\frac{2q}{m}+\gamma (2D+1)\sqrt{\frac qm}.
\]
Taking the union bound over the \(\binom q2\) pairs gives
\[
  \varepsilon_m \le \sum_{0\le a<b<q}\Pr[|C_{B,a}-C_{B,b}|\le 2D] \le \binom q2\left(\frac{2q}{m} + \gamma(2D+1)\sqrt{\frac qm}\right).
\]

\smallskip
\noindent\emph{Combining the blocks.}
Since every block has length at least \(n/(2p)\), the one-block
estimate gives a common upper bound
\[
  \varepsilon=\min\left\{1,K_p\frac{D+1}{\sqrt n}\right\}
\]
on the probability of a near tie in any block, where \(K_p\) depends only on \(p\). Thus the probability that zero leads by more than \(2D\) in a block is between \((1-\varepsilon)/q\) and \(1/q\). The blocks are independent, so multiplying these bounds gives
\[
  q^{-p}(1-\varepsilon)^p\le \rho_{p,n,D}\le q^{-p}.
\]
Since \(1-(1-\varepsilon)^p\le p\varepsilon\), it follows that
\[
  0\le q^{-p}-\rho_{p,n,D}   \le p q^{-p}K_p\frac{D+1}{\sqrt n},
\]
as claimed in \Cref{eq:clb-rho}.
\end{proof}

\end{document}